\documentclass[11pt,letterpaper]{article}
\usepackage[margin=.75in,top=.85in,bottom=.85in]{geometry}
\usepackage[font=small,labelfont=bf]{caption}
\usepackage[numbers,sort&compress]{natbib}
\usepackage[T1]{fontenc}
\usepackage{lmodern}
\usepackage{amsmath,amssymb}
\usepackage{graphicx,booktabs,array}
\usepackage{float}
\usepackage[dvipsnames]{xcolor}
\usepackage{tikz}
\usepackage{placeins}
\usepackage[normalem]{ulem}
\usepackage{authblk}

\usepackage{microtype}
\usepackage[hyperfootnotes=false]{hyperref}
\hypersetup{colorlinks=true,linkcolor=NavyBlue,citecolor=ForestGreen,urlcolor=NavyBlue,
 pdftitle={ParticleCraft: An Adaptive Algorithm for Brownian Particle Systems with Singular Attraction},
 pdfauthor={Hakeem Hannoon, Damir Kinzebulatov, Alexey Shevyakov}}
\numberwithin{equation}{section}
\newcommand{\Prob}{\mathbb P}
\newcommand{\E}{\mathbb E}

\title{ParticleCraft: An Adaptive Algorithm for Brownian Particle
Systems with Singular Attraction}

\author[1]{Hakeem Hannoon\thanks{\texttt{hakeemhannoon@gmail.com}}}
\author[2]{Damir Kinzebulatov\thanks{\texttt{damir.kinzebulatov@mat.ulaval.ca}}}
\author[1]{Alexey Shevyakov\thanks{Corresponding author: \texttt{shevyakov@math.usask.ca}}}

\affil[1]{Department of Mathematics and Statistics,
  University of Saskatchewan,\\
  Saskatoon, SK S7N 5E6, Canada}
\affil[2]{D\'epartement de math\'ematiques et de statistique,
  Universit\'e Laval,\\
  Qu\'ebec, QC G1V 0A6, Canada}

\date{}

\begin{document}
\maketitle
\begin{abstract}
Brownian particles with singular pairwise attraction present two related
computational difficulties: close encounters introduce short time scales,
and finite observations detect finite small configurations rather than exact
collisions. We develop and test a simulation algorithm for contraction,
expansion and the geometry of designated particle groups in free space.
The method combines a localized modification of the pairwise interaction, 
adaptive stochastic time integration, and shifted first-passage
detection. Exact results for the squared Bessel spread process provide
reference probabilities and clarify the roles of observation time and
stopping levels. Comparisons with backward-equation solutions, time-step
refinement and modification-radius variation are used to quantify numerical sensitivity.
As applications, we study the influence of surrounding particles on a
designated subset and illustrate contraction and shape evolution in clouds
containing up to 300 particles. The accompanying C source and Python
interface support individual trajectories, parameter sweeps, saved-state
continuation and Slurm execution. Reproducible examples include inputs,
verified outputs, execution records and standalone MATLAB figure scripts.
A live cluster test verifies continuation across compute nodes and exact
agreement with an uninterrupted trajectory within the same executable build.
\end{abstract}
\noindent\textbf{Keywords:} Brownian dynamics; singular interaction; first-passage probability; adaptive time integration; particle simulation

\section*{Program summary}
\begin{small}
\noindent\emph{Program title:} ParticleCraft.\\
\emph{Program version:} v0.2.0-rc1.\\
\emph{CPC Library link:} Pending CPC Program Library deposit.\\
\emph{Developer's repository link:} \url{https://github.com/Hakeem-Hannoon/ParticleCraft}.\\
\emph{Licensing provisions:} MIT.\\
\emph{Programming languages:} C and Python~3.10 or newer;
MATLAB for optional figures (tested with R2025b).\\
\emph{Supplementary material:} Source code, input files, verified sample
outputs, standalone figure scripts, and local and cluster test records.

\smallskip\noindent\emph{Nature of problem:}
Stochastic differential equations (SDEs) with singular attractive drift describe interacting particles 
whose collective motion can lead to clustering and collisions, and arise in models of diffusion, aggregation, and chemotaxis.
The observables include probabilities and times of
reaching prescribed particle cloud contraction or expansion levels, together with the
spread and shape of designated groups. Close encounters, missed
between-step boundary crossings, and incomplete trajectories must be
controlled when estimating these quantities from finite ensembles.

\smallskip\noindent\emph{Solution method:}
A localized drift modification is combined with adaptive stochastic
Heun integration and consistent subdivision of Brownian increments.
Step limits account for noise, deterministic motion, drift variation and
proximity to observation levels. Shifted detection levels reduce
first-passage bias. Independent trajectories retain their random
identities and numerical states across continuation. Completed results
are aggregated into probability, time and geometry
statistics. Two-particle backward equations and numerical refinement
provide accuracy comparisons.

\smallskip\noindent\emph{Additional comments and restrictions:}
Simulation and CSV analysis require GCC and the Python standard library.
The tested platforms are Windows, Ubuntu and Linux compute nodes on Digital Research Alliance of Canada clusters.
Each trajectory uses one CPU core; Slurm arrays distribute independent paths.
Automatic requeue requires permission from the cluster scheduler.
Binary continuation requires a compatible checkpoint format and the same
executable and parameters. The examples provide complete coordinate and
event records; storage use depends on the requested sampling frequency.
\end{small}

\section{Introduction}\label{sec:intro}

A cloud of particles subject to random motion and mutual attraction can
expand, gather temporarily, or collapse into a single point. The cloud's behavior depends on the strength of attraction, the spatial dimension, the number of particles, and other factors like the initial configuration of the particles. Numerical simulation appears to offer a direct way of distinguishing these possibilities by following many trajectories and tracking their behavior in Monte Carlo experiments. The difficulty is that numerical observations are necessarily finite; a cloud that becomes very small has not necessarily collapsed into a point, and a cloud that reaches a large radius may not continue expanding indefinitely. We aim to distinguish the mathematical events of exact collision and unbounded expansion from the finite-threshold events observed in numerical simulations.

We begin with a particle model for which the total spread has an exact scalar description. This provides a physical interpretation of the critical attraction strengths and quantitative tests for a numerical method. We use exact results for the squared Bessel spread process and finite-time backward equations to establish quantitative references for numerical simulation. Our main contribution is a unified computational framework that combines localized modification of singular interactions, adaptive stochastic integration with consistent subdivision of Brownian increments, and shifted first-passage detection. We assess the numerical sensitivity of this approach through time-step refinement, modification-radius variation, and comparisons with reference probabilities. We then apply the method to study how surrounding particles affect the contraction and geometry of designated subsets, including configurations containing up to 300 particles. The resulting framework provides a basis for investigating more general particle systems, including those with anisotropic attraction or temporally correlated forcing, for which exact first-passage results may be unavailable.

\subsection{The particle model and the size of the cloud}

Consider $N$ particles in $\mathbb R^d$, $d\ge2$, with independent Brownian
motions and an attractive inverse-distance drift:
\begin{equation}\label{eq:particles}
dX_t^i=-\frac{\kappa}{N}\sum_{j\ne i}
\frac{X_t^i-X_t^j}{|X_t^i-X_t^j|^2}
\mathbf1_{\{X_t^i\ne X_t^j\}}\,dt+\sqrt2\,dB_t^i,
\qquad X_0^i=x_0^i.
\end{equation}
The noise $\sqrt2$ normalization corresponds to unit diffusivity in each coordinate;
$\kappa\ge0$ measures the attraction relative to that diffusion. The drift
is generated by an attractive logarithmic pair potential. In two dimensions this is
the interaction associated with the finite-particle approximation of the Keller--Segel model of chemotaxis
\cite{FJ,FTcoll}. The drift is invariant under diffusive scaling, i.e., zooming in does not change the equation and this does not make the interaction term smaller than the diffusion. As the particles approach each other, the drift becomes singular. Let us emphasize that having the indicator in \eqref{eq:particles} defines the drift when the particles collide, but this does not by itself prescribe a continuation of the process through this collision.

The appropriate collective size of the cloud variable is the spread
\begin{equation}\label{eq:Rpair}
R_t=\frac{1}{4N}\sum_{i,j=1}^N|X_t^i-X_t^j|^2.
\end{equation}
In terms of the centre of mass $\bar X_t=N^{-1}\sum_iX_t^i$, this is
\begin{equation}\label{eq:Rcom}
R_t=\frac12\sum_{i=1}^N|X_t^i-\bar X_t|^2.
\end{equation}
Thus $R$ measures internal size, independently of translation of the cloud.
It vanishes exactly when all particles coincide. The squared radius of
gyration is $R_g^2=2R/N$: multiplying $R$ by four doubles the root-mean-square
radius, rather than multiplying that radius by four.

For the singular interaction, the pair contributions to the drift of $R$
cancel their dependence on the instantaneous shape. Up to the lifetime of
the particle dynamics, the resulting scalar equation is
\begin{equation}\label{eq:BESQ}
dR_t=\delta\,dt+2\sqrt{R_t}\,dW_t,
\qquad \delta=(N-1)\left(d-\frac{\kappa}{2}\right),\qquad R_0>0,
\end{equation}
where $W$ is a one-dimensional Brownian motion. This is a squared Bessel process. The thermal noise components driving the dynamics of each particle contribute $d(N-1)$ to the drift $\delta$, and the attraction contributes $-\kappa(N-1)/2$. This construction is fundamental in the analysis of particles \eqref{eq:particles} and has been exploited in
\cite{FJ,FTcoll}. 

In the rest of this section, we describe the theory of \eqref{eq:particles} and introduce events that numerical simulations can robustly identify as collisions. This applies to all particles or designated groups of particles. We obtain these results by specifying the theory of Bessel processes for our model. And after that in Section~\ref{sec:numerics}, we introduce a robust and efficient numerical algorithm for particle system \eqref{eq:particles} and then discuss agreement between the resulting numerical simulations and the theory.

\subsection{The ideal collision regimes}

We call the description with the singular drift, exact collision at $R=0$,
and no imposed outer stopping level the \emph{ideal case}. Its long-time
classification is most simply stated in terms of $\delta$:
\begin{enumerate}
\item If $\delta\ge2$, a cloud started with $R_0>0$ never reaches zero.
\item If $0<\delta<2$, the scalar spread reaches zero in finite time almost
surely. Its standard reflecting continuation leaves zero immediately and
returns repeatedly, spending zero total time there. This is the scalar
description of transient collisions.
\item If $\delta\le0$, zero is reached in finite time almost surely. At
$\delta=0$ it is absorbing. For $\delta<0$ we stop the process at its first
zero and retain zero under an absorbing collapse convention: continuing the
unchanged negative-drift equation would not describe spread $R_t$.
\end{enumerate}
These statements can be used to characterize the first collision of all particles, but they cannot be used to infer that the original particle system continues to exist in the classical sense after the first collision, even when the scalar process $R_t$ does \cite{RY,L,FTcoll}. This classification and the other results used below on the boundary behavior of the scalar process $R_t$ are classical \cite{RY,L}.

The corresponding threshold attraction strengths are
\begin{equation}\label{eq:critical}
\kappa_\star=2\left(d-\frac{2}{N-1}\right),
\qquad \kappa_{\star\star}=2d.
\end{equation}
For $\kappa\le\kappa_\star$, exact collision of the scalar spread is
a.s. impossible; for $\kappa_\star<\kappa<\kappa_{\star\star}$, it is possible
with the transient behavior just described; and for
$\kappa\ge\kappa_{\star\star}$ it lies in the absorbing collapse regime.
We refer to these as the lower and upper critical values. 

The borderline $\kappa=\kappa_\star$ deserves special attention. Here
$\delta=2$: the unrestricted scalar process eventually reaches every fixed
positive level $a<R_0$, almost surely, yet never reaches zero. The cloud can
therefore become arbitrarily compact without an exact collision; see
\cite[Ch.~XI]{RY} and \cite[Sec.~2]{DH}. For $\delta>2$, even reaching a given
small positive level is no longer certain. This distinction is the first
reason why a finite-resolution collision detector must be interpreted
carefully.

\subsection{Collision probabilities in the ideal regimes}

For an observation time $T$, let
\[
\tau_0=\inf\{t\ge0:R_t=0\},\qquad
P_0(\kappa,T)=\Prob_{R_0}(\tau_0\le T).
\]
The ideal collision regimes describe the long-time behaviour of the process. Their implications can be illustrated by plotting the probability of collision by time \(T\) for increasing values of \(T\). For \(\delta<2\), the distribution of the first time at which the spread \(R_t\) reaches zero is known explicitly. With $\nu=1-\delta/2>0$,
\[
\tau_0\ \overset{\mathrm{law}}=\ \frac{R_0}{2G},
\]
where \(G\) is a positive random variable with gamma distribution of shape \(\nu\) and scale \(1\), with probability density 
\[
f_G(g)=\frac{g^{\nu-1}e^{-g}}{\Gamma(\nu)},\qquad g>0.
\]
The probability of collision by time \(T\) is given by
\begin{equation}\label{eq:P0}
P_0(\kappa,T)
=\Pr\!\left(G\geq\frac{R_0}{2T}\right)
=\frac{\Gamma\!\left(\nu,R_0/(2T)\right)}{\Gamma(\nu)},
\end{equation}
where
\[
\Gamma(\nu,x)=\int_x^\infty s^{\nu-1}e^{-s}\,ds,
\qquad
\Gamma(\nu)=\Gamma(\nu,0)
\]
are the upper incomplete gamma function and the gamma function, respectively.  For \(\delta\ge2\), \(P_0(\kappa,T)=0\). These formulas give the probability that the squared Bessel process \(R_t\) reaches zero by time \(T\). They describe whole-cloud collision provided that the particle dynamics remain well defined and their spread obeys the equation \eqref{eq:BESQ} up to that time \cite{MG}.

\begin{figure}[htbp]
\centering
\includegraphics[width=\linewidth]{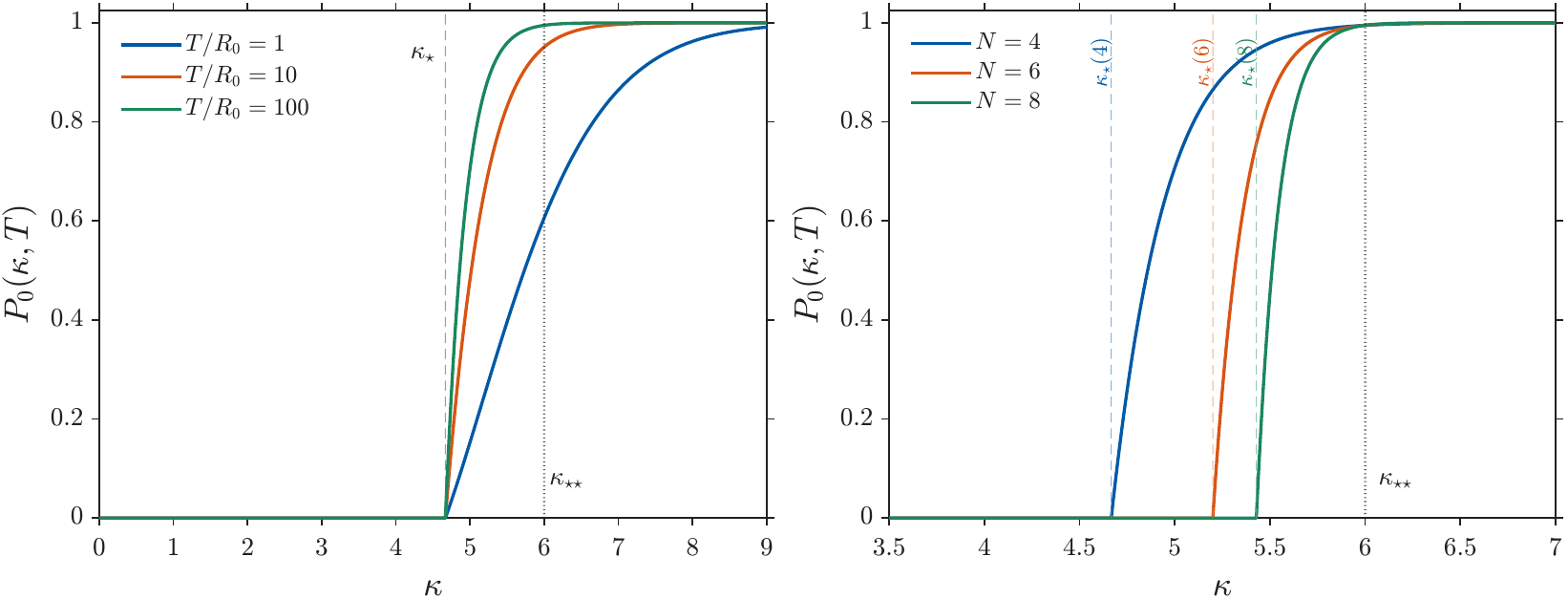}
\caption{Collision probability $P_0(\kappa,T)$ \eqref{eq:P0}
in spatial dimension $d=3$. Left: particle number $N=4$
and observation times $T/R_0=1,10,100$.
Right: $N=4,6,8$ at $T/R_0=100$.
Dashed vertical lines indicate the lower critical attraction
strengths $\kappa_\star$ \eqref{eq:critical}; the dotted line
indicates the upper critical attraction strength
$\kappa_{\star\star}=6$.}
\label{fig:ideal}
\end{figure}

In Figure~\ref{fig:ideal}, the collision probability $P_0(\kappa,T)$ \eqref{eq:P0} is plotted against the attraction strength $\kappa$. The dependence of the collision probability $P_0(\kappa,T)$
\eqref{eq:P0} on the observation time $T$ and initial spread $R_0$
is through the ratio $T/R_0$. At fixed $R_0$, increasing $T$
increases $P_0(\kappa,T)$, since collisions occurring during the
additional observation time are included.

For a fixed probability $p\in(0,1)$, let $\kappa_p(T)$ satisfy
$P_0(\kappa_p(T),T)=p$. As $T\to\infty$, $\kappa_p(T)$ approaches
the lower critical attraction strength $\kappa_\star$
\eqref{eq:critical} from above. The limiting collision probability is
\begin{equation}\label{eq:P0limit}
\lim_{T\to\infty}P_0(\kappa,T)=
\begin{cases}
0, & \kappa\le\kappa_\star,\\
1, & \kappa>\kappa_\star.
\end{cases}
\end{equation}

For fixed $\kappa>\kappa_\star$, the probability that collision
has not occurred by time $T$ satisfies
\begin{equation}\label{eq:P0asymptotic}
1-P_0(\kappa,T)\sim
\frac{(R_0/(2T))^\nu}{\Gamma(\nu+1)},
\qquad
\nu=\frac{N-1}{4}(\kappa-\kappa_\star)>0,
\qquad
\frac{T}{R_0}\to\infty.
\end{equation}
When $\kappa$ is close to $\kappa_\star$, the exponent $\nu$
is small, so this probability decreases slowly with $T$.
Therefore, the collision probability $P_0(\kappa,T)$
\eqref{eq:P0} can remain substantially below one even for
large observation times.

There is no requirement that the finite-time transition lie entirely between
the two critical values. In particular,
$P_0(\kappa_{\star\star},T)=\exp[-R_0/(2T)]$, which is below one at every
finite $T$. Nor should the first-arrival curve have a special feature at
$\kappa_{\star\star}$: it contains no observations of what happens after
arrival. 

At the upper critical attraction strength $\kappa_{\star\star}$
\eqref{eq:critical}, the Bessel dimension is $\delta=0$, and
\eqref{eq:P0} yields
\begin{equation}\label{eq:P0upper}
P_0(\kappa_{\star\star},T)
=\exp\!\left(-\frac{R_0}{2T}\right)<1,
\qquad 0<T<\infty.
\end{equation}
Thus, at finite observation time $T$, the increase of the collision
probability $P_0(\kappa,T)$ towards one extends beyond
$\kappa_{\star\star}$. The probability $P_0(\kappa,T)$ varies
smoothly through this critical value. The distinction between
transient and absorbing collisions at $\kappa_{\star\star}$
concerns the evolution of $R_t$ after it first reaches zero,
whereas $P_0(\kappa,T)$ records whether that first arrival
occurs by time $T$.

\FloatBarrier
\subsection{Collisions of subsets of particles}

The next question is whether a smaller group of particles can meet before the entire
cloud does. For a prescribed set $I$ of $k$ particles, define
\begin{equation}\label{eq:Rt:I}
R_t^S=\tfrac12\sum_{i\in S}|X_t^i-\bar X_t^S|^2
\end{equation}
using its own centre
$\bar X_t^S=k^{-1}\sum_{i\in S}X_t^i$. Its internal noise and attraction give
the Bessel dimension
$\delta_k=(k-1)(d-\kappa k/(2N))$. The levels at which this dimension equals
two and zero are given by
\begin{equation}\label{eq:subsetcritical}
\kappa_\star(k)=\frac{2N}{k}\left(d-\frac{2}{k-1}\right),
\qquad
\kappa_{\star\star}(k)=\frac{2dN}{k},\qquad 2\le k\le N.
\end{equation}
For an isolated group of $k$ particles interacting with attraction
coefficient $\kappa/N$, the spread $R_t^I$ \eqref{eq:Rt:I}
satisfies a squared Bessel equation with dimension $\delta_k$.
The three collision regimes correspond to $\delta_k\ge2$,
$0<\delta_k<2$, and $\delta_k\le0$. 

For a proper subset $I$ inside an interacting cloud, particles
outside $I$ add a configuration-dependent drift. While those particles
remain sufficiently separated from the group, the Bessel description determines the
leading local collision behavior, but it does not make $R^I$ a Bessel process itself.
The rigorous planar collision analysis carried out in \cite{FTcoll}
illustrates both the usefulness of these local dimensions and the
additional constraints imposed by the surrounding system. 
We therefore must and will distinguish discussing thresholds
\eqref{eq:subsetcritical} from a claim that a designated subset has the
first-arrival law as if it was isolated from the rest of the particles.

\begin{figure}[htbp]
\centering
\includegraphics[width=\linewidth]{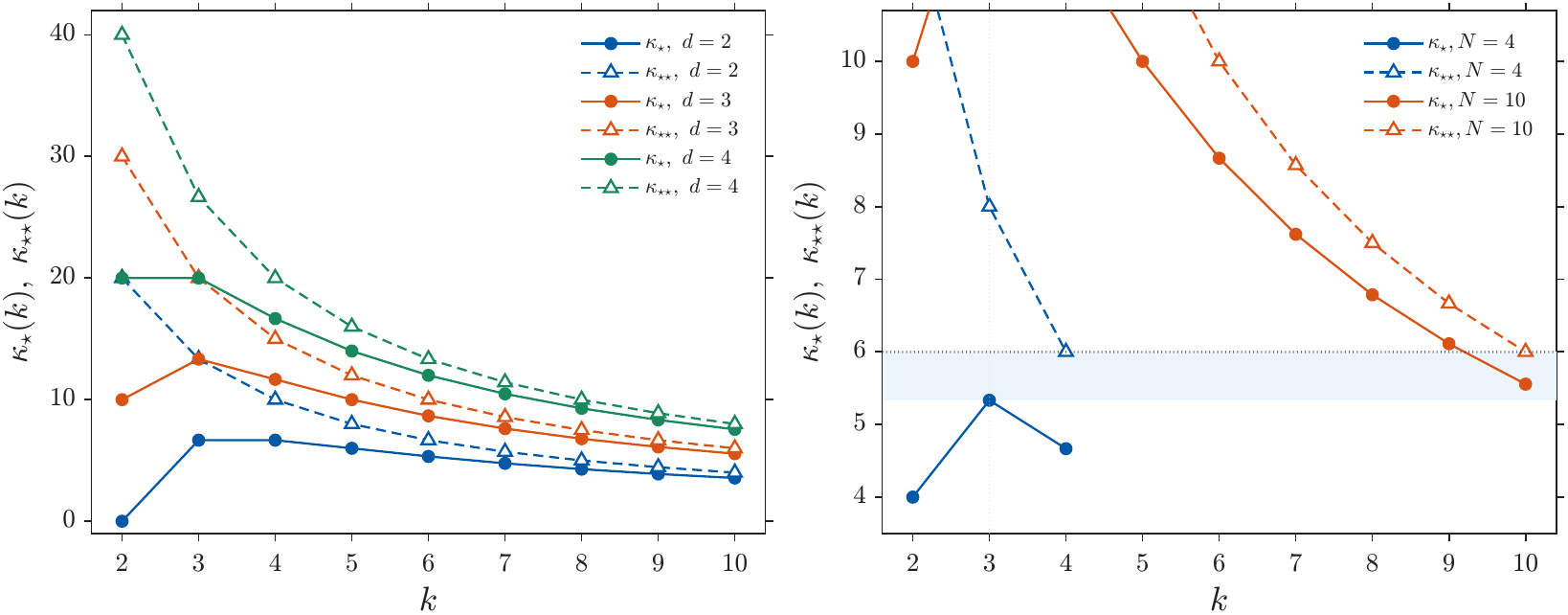}
\caption{The discrete threshold families \eqref{eq:subsetcritical}.
Filled circles mark $\kappa_\star(k)$ and open triangles
$\kappa_{\star\star}(k)$. 
Left: $N=10$ in dimensions $d=2,3,4$. Right: a vertical enlargement
for $d=3$ and $N=4,10$. The band marks $16/3<\kappa<6$ between the lower triple threshold and the upper
whole-cloud threshold for $N=4$. }
\label{fig:subsets}
\end{figure}

In Figure~\ref{fig:subsets}, the critical attraction strengths
$\kappa_\star(k)$ and $\kappa_{\star\star}(k)$
\eqref{eq:subsetcritical} are plotted against the number of particles
$k\in\{2,\ldots,N\}$ in the subset.
The upper critical strength $\kappa_{\star\star}(k)$ decreases
with $k$. The dependence of the lower critical strength
$\kappa_\star(k)$ on $k$ varies with the spatial dimension $d$:
for $d=2$, its maximum occurs at $k=3,4$; for $d=3$, at $k=3$;
and for $d=4$, at $k=2,3$, provided these subset sizes are
available. For $d>4$, $\kappa_\star(k)$ decreases with $k$. In two dimensions, the lower critical strength for a pair is
$\kappa_\star(2)=0$. For an isolated pair, any $\kappa>0$
therefore gives $\delta_2<2$, so collision is accessible.
At $\kappa=0$, $\delta_2=2$, hence two independent planar Brownian
particles starting at distinct positions have zero probability
of collision.

The distance between the full-cloud critical attraction strength thresholds
\eqref{eq:critical} is
\begin{equation}\label{eq:criticalwidth}
\kappa_{\star\star}(N)-\kappa_\star(N)=\frac{4}{N-1},
\end{equation}
which decreases with $N$ (Figure~\ref{fig:ideal}). For a subset of $N-1$ particles, \eqref{eq:subsetcritical} yields
\begin{equation}\label{eq:subsetthresholdcomparison}
\kappa_\star(N-1)<\kappa_{\star\star}(N)=2d
\quad\Longleftrightarrow\quad
d<\frac{2N}{N-2},\qquad N>2.
\end{equation}
When this inequality holds, there is an interval of attraction
strengths for which collision of an isolated $(N-1)$-particle
group is accessible while the full-cloud spread remains in
the transient collision regime. In particular, for $d=3$ and $N=4$, 
collision of an isolated three-particle group is accessible for $\kappa>16/3$, while the four-particle
cloud remains in the transient collision regime for $\kappa<6$.
Both conditions hold for $16/3<\kappa<6$. For $d=3$ and $N=10$, collision of an isolated nine-particle
group requires $\kappa>55/9$, whereas the ten-particle spread
enters the absorbing collision regime at $\kappa=6<55/9$.

\FloatBarrier
\subsection{Finite observation}

While the ideal case is a fundamental theoretical model, for practical calculations
one must specify what counts as an observed event. Let $0<a<R_0<b$ be two
spread levels and define
\begin{equation}\label{eq:stops}
\tau_a=\inf\{t\ge0:R_t\le a\},\qquad
\tau_b=\inf\{t\ge0:R_t\ge b\}.
\end{equation}
Each trajectory is observed until the occurrence of any one of the following events:
\begin{enumerate}
  \item the spread $R_t$ reaches the lower level $a$, 
  \item $R_t$ reaches the upper level $b$, or
  \item the observation time $T$ is reached.
\end{enumerate}
The probability of reaching $a$ first and by time $T$ is
\begin{equation}\label{eq:Pab}
P_{a,b}(\kappa,T)=\Prob_{R_0}(\tau_a\le T,\ \tau_a<\tau_b).
\end{equation}

At fixed $\kappa$ and $R_0$, increasing $T$ or $b$ increases $P_{a,b}(\kappa,T)$, while decreasing $a$ decreases it. These parameters specify the observed event; the numerical time step controls the accuracy with which its probability is computed. Recovering the exact-collision probability $P_0(\kappa,T)$ \eqref{eq:P0} requires $a\downarrow0$ and removal of the upper stopping level, $b\to\infty$, at fixed $T$.

Moreover, at the lower critical attraction strength $\kappa_\star$, where $\delta=2$, the order of the limits $a\downarrow0$ and $T\to\infty$ matters. For the process \eqref{eq:BESQ} with no upper stopping level,
\begin{equation}\label{eq:criticalorder}
\lim_{a\downarrow0}\lim_{T\to\infty}
\Prob_{R_0}(\tau_a\le T)=1,
\qquad
\lim_{T\to\infty}\lim_{a\downarrow0}
\Prob_{R_0}(\tau_a\le T)=0.
\end{equation}
Every fixed level $0<a<R_0$ is eventually reached with probability one. On every finite interval $[0,T]$, however, the continuous process $R_t$ has a strictly positive minimum with probability one \cite{RY,L}.

The observation time $T$ and stopping levels $a,b$ determine
which events contribute to $P_{a,b}(\kappa,T)$ \eqref{eq:Pab}.
A finite $T$ excludes arrivals at $a$ after time $T$, while
$a>0$ defines contraction of the cloud to a positive spread rather than
collision at $R_t=0$. Stopping at $b$ excludes trajectories
that subsequently return to $a$. For the process continued
beyond its first arrival at $b$,
\begin{equation}\label{eq:return}
\Prob_{R_0}(\tau_a\le T)=P_{a,b}(\kappa,T)
+\Prob_{R_0}(\tau_b<\tau_a\le T).
\end{equation}
The second term is the probability of reaching $b$ first
and then $a$ by time $T$.

Choosing $a=qR_0$, with $0<q<1$, specifies a contraction
to the fraction $q$ of the initial spread. The corresponding
first-arrival time is
\begin{equation}\label{eq:tauq}
\tau_q=\inf\{t\ge0:R_t\le qR_0\}=\tau_a.
\end{equation}

For the squared Bessel process $R_t$ \eqref{eq:BESQ}, let
$p_{a,b}(r)$ denote the probability of reaching $a$ before $b$,
starting from $R_0=r$, with no time limit:
\begin{equation}\label{eq:pabdef}
p_{a,b}(r)=\Prob_r(\tau_a<\tau_b).
\end{equation}
Conditioning on the spread after a short time interval yields
the backward equation
\begin{equation}\label{eq:pabode}
2r\,p_{a,b}''(r)+\delta\,p_{a,b}'(r)=0,
\qquad a<r<b,
\qquad p_{a,b}(a)=1,\quad p_{a,b}(b)=0.
\end{equation}
Integrating $p_{a,b}'(r)\propto r^{-\delta/2}$ gives
\cite{L}
\begin{equation}\label{eq:pab}
p_{a,b}(r)=
\begin{cases}
\displaystyle\frac{b^\nu-r^\nu}{b^\nu-a^\nu},
& \nu=1-\delta/2\ne0,\\[7pt]
\displaystyle\frac{\log(b/r)}{\log(b/a)},&\delta=2.
\end{cases}
\end{equation}

For a finite observation time $t$, define
\begin{equation}\label{eq:udef}
u(r,t)=\Prob_r(\tau_a\le t,\ \tau_a<\tau_b),
\qquad P_{a,b}(\kappa,T)=u(R_0,T).
\end{equation}
The corresponding backward problem is
\begin{equation}\label{eq:backward}
\begin{aligned}
\partial_tu&=2r\,\partial_{rr}u+\delta\,\partial_ru,
&&a<r<b,\quad t>0,\\
u(a,t)&=1,\qquad u(b,t)=0,
&&t>0,\\
u(r,0)&=0,
&&a<r<b.
\end{aligned}
\end{equation}
The solution $u(r,t)$ of \eqref{eq:backward}, evaluated at
$r=R_0$ and $t=T$, gives the probability
$P_{a,b}(\kappa,T)=u(R_0,T)$ \eqref{eq:Pab}
for comparison with particle simulations.

The dependence of the first-passage probability on the observation levels $a$ and $b$ follows directly from \eqref{eq:pab}. For example, for $R_0=1$, $a=0.05$, and $b=4$, the infinite-time probability $p_{a,b}(R_0)$ \eqref{eq:pab} at the critical attraction strengths \eqref{eq:critical} is
\begin{equation}\label{eq:criticalp}
\left.p_{a,b}(1)\right|_{\kappa=\kappa_\star}
=\frac{\log4}{\log80}\simeq0.31636,
\qquad
\left.p_{a,b}(1)\right|_{\kappa=\kappa_{\star\star}}
=\frac{3}{3.95}\simeq0.75949.
\end{equation}

These values describe the probability of reaching the prescribed positive spread level $a$ before reaching $b$. They are not probabilities of exact collision at $R_t=0$. For fixed $a$ and $b$, they are the limits of $P_{a,b}(\kappa,T)$ as the observation time $T$ tends to infinity:
\begin{equation}\label{eq:Pablimit}
\lim_{T\to\infty}P_{a,b}(\kappa,T)=p_{a,b}(R_0).
\end{equation}

\begin{figure}[htbp]
\centering
\includegraphics[width=\linewidth]{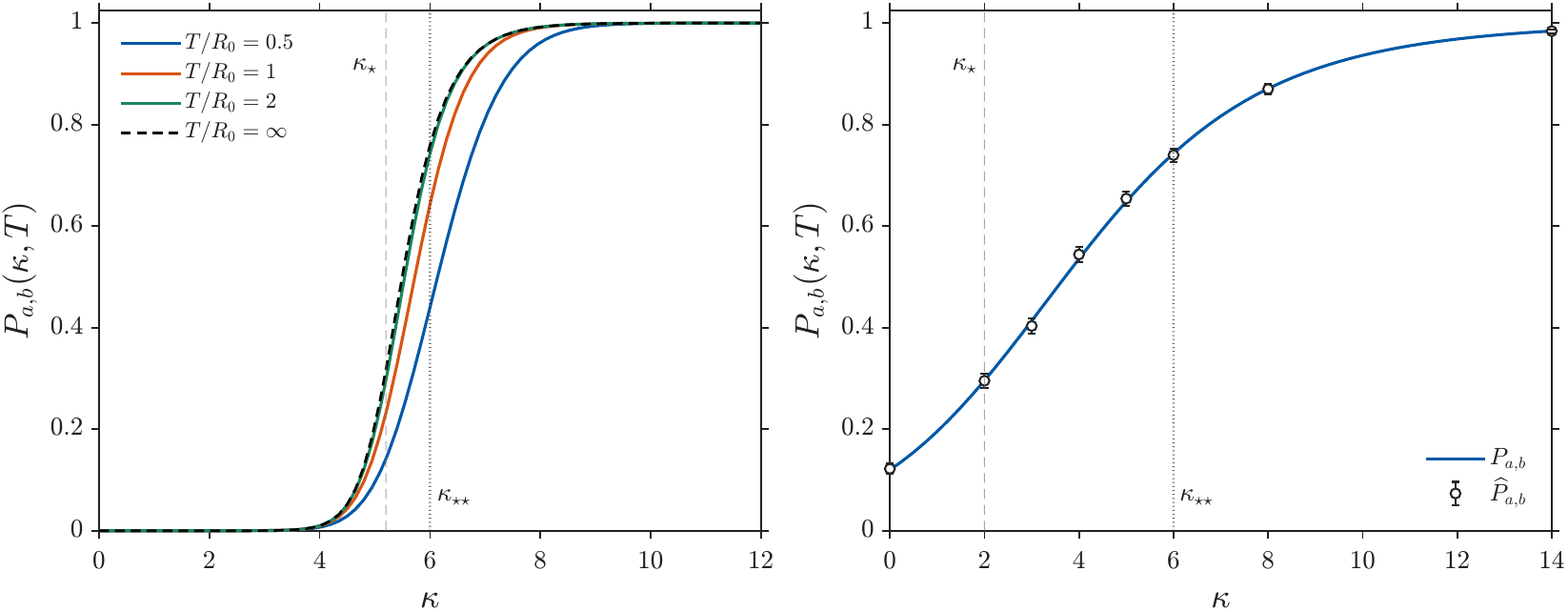}
\caption{Probability $P_{a,b}(\kappa,T)$ \eqref{eq:Pab}
of reaching the lower spread level $a$ before $b$ and by time $T$,
with $d=3$, $R_0=1$, $a=0.05$, and $b=4$.
Left: $N=6$, $T=0.5,1,2$; the dashed curve is
$p_{a,b}(R_0)$ \eqref{eq:pab}.
Right: $N=2$, $T=2$; symbols show
$\widehat P_{a,b}(\kappa,T)$ \eqref{eq:Phatab}
with pointwise 95\% binomial confidence intervals.
Solid curves are calculated from \eqref{eq:backward}.
Vertical dashed and dotted lines mark $\kappa_\star$
and $\kappa_{\star\star}$ \eqref{eq:critical}, respectively.}
\label{fig:finite}
\end{figure}

In Figure~\ref{fig:finite}, left, the probability
$P_{a,b}(\kappa,T)$ \eqref{eq:Pab} is plotted for $N=6$
particles in spatial dimension $d=3$, with initial spread
$R_0=1$, stopping levels $a=0.05$, $b=4$, and observation
times $T=0.5,1,2$. Increasing $T$ brings these curves towards
the infinite-time probability $p_{a,b}(R_0)$ \eqref{eq:pab}.

For $M$ simulated trajectories with all outcomes determined,
let $m_a$ count those satisfying $\tau_a\le T$ and
$\tau_a<\tau_b$. The estimated probability is
\begin{equation}\label{eq:Phatab}
\widehat P_{a,b}(\kappa,T)=\frac{m_a}{M}.
\end{equation}
The total $M$ includes trajectories that reach $b$ first
or reach neither level by time $T$.

In Figure~\ref{fig:finite}, right, the probability calculated
from \eqref{eq:backward} is compared with the simulation
estimate $\widehat P_{a,b}(\kappa,T)$ \eqref{eq:Phatab}
for $N=2$, $d=3$, and $T=2$. Each of eight attraction
strengths uses $M=4096$ trajectories. For two particles,
\begin{equation}\label{eq:pairspread}
R_t=\frac{|X_t^1-X_t^2|^2}{4}.
\end{equation}
The drift modification (see Section~\ref{sec:force-modification} below) changes the interaction
only at particle separations below
$\varepsilon\simeq 0.02236$ in these simulations.
Throughout the observation interval $a\le R_t\le b$,
the separation satisfies
\begin{equation}\label{eq:pairseparation}
|X_t^1-X_t^2|\ge2\sqrt a\simeq0.447>\varepsilon.
\end{equation}
Thus the drift retains its singular-model expression
throughout this interval, and the spread satisfies
\eqref{eq:BESQ} up to the stopping time. This justifies
comparison with the solution of \eqref{eq:backward}.

\clearpage

\section{A robust and efficient simulation algorithm in \texorpdfstring{$d\geq2$}{d >= 2} dimensions} \label{sec:numerics}

\subsection{Solver objectives and measured quantities}

We develop a numerical solver for the particle positions $X_t^i$
\eqref{eq:particles} that estimates the probability
$P_{a,b}(\kappa,T)$ \eqref{eq:Pab}, the distributions of
first-arrival times $\tau_a$, $\tau_b$, and the evolution of
the size and shape of particle groups. The solver 
accommodates a range of particle numbers $N$, spatial dimensions
$d$, and attraction strengths $\kappa$. Each simulation is
specified by these parameters, the initial particle positions
$x_0^i$, the observation levels $a,b$, and the observation time $T$.

The contraction probability $F_a(t)$ is the probability that the cloud
reaches the lower spread level $a$ by time $t$, before reaching the upper
level $b$. The expansion probability $F_b(t)$ is the probability of reaching
the upper level first, by time $t$. In terms of the first-passage times
$\tau_a$ and $\tau_b$ \eqref{eq:stops}, they are given by
\begin{equation}\label{eq:incidence}
F_a(t)=\Prob(\tau_a\le t,\ \tau_a<\tau_b),\qquad
F_b(t)=\Prob(\tau_b\le t,\ \tau_b<\tau_a).
\end{equation}
The survival probability $S(t)$ is the probability that the spread has
remained between the two observation levels throughout the interval from
zero to $t$:
\begin{equation}\label{eq:survival}
S(t)=\Prob(\tau_a>t,\ \tau_b>t)=1-F_a(t)-F_b(t).
\end{equation}
Here survival means continued observation before either level is reached.
These three probabilities partition the ensemble into clouds that have
contracted first, expanded first, or reached neither level. At the
observation horizon, the contraction probability agrees with
\eqref{eq:Pab}:
\begin{equation}\label{eq:incidence-horizon}
F_a(T)=P_{a,b}(\kappa,T).
\end{equation}

\begin{figure}[htbp]\centering
\includegraphics[width=\linewidth]{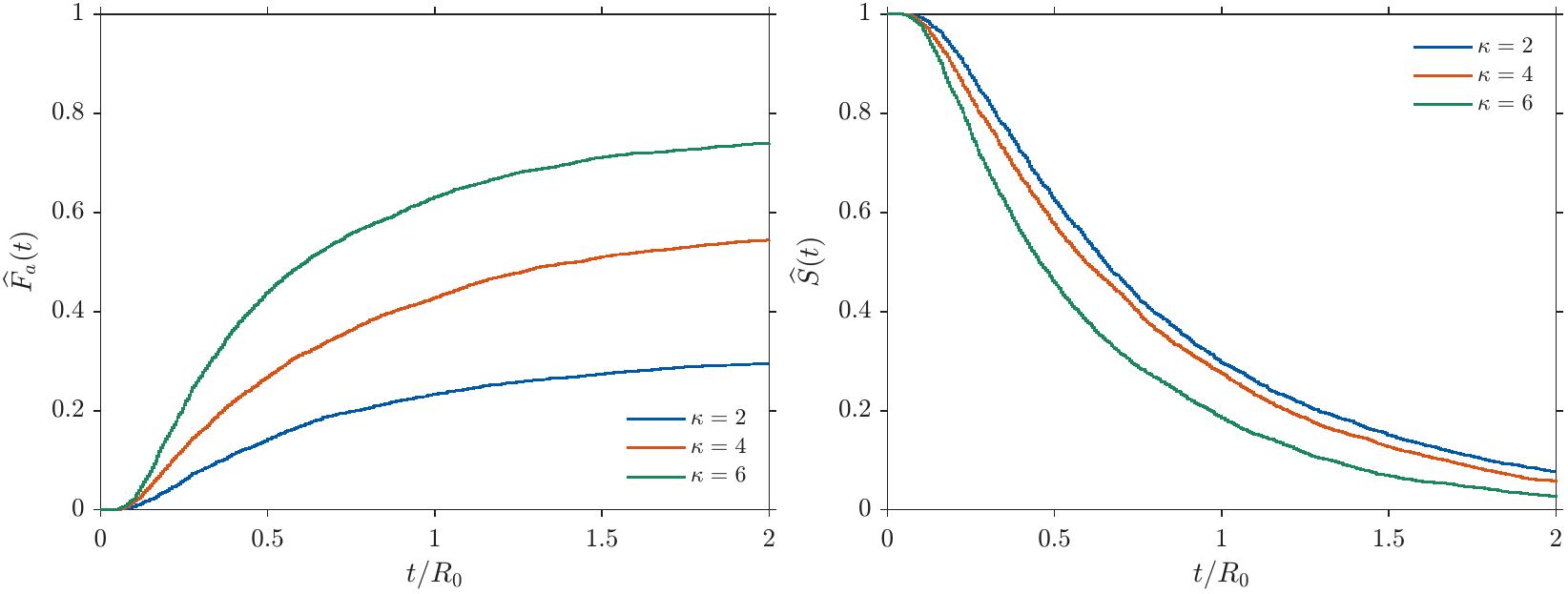}
\caption{Estimated contraction probability $\widehat F_a(t)$ and survival
probability $\widehat S(t)$ from \eqref{eq:empirical-incidence}, for
$N=2$, $d=3$, $R_0=1$, $a=0.05$, $b=4$, $T=2$ and the indicated
couplings. Each curve is estimated from 4096 independent simulated trajectories.}
\label{fig:observables}
\end{figure}

For an ensemble of $M$ independent simulated trajectories, let $n_a(t)$
and $n_b(t)$ count the trajectories that reach the respective observation
level first, by time $t$. The estimated contraction, expansion and survival
probabilities are
\begin{equation}\label{eq:empirical-incidence}
\widehat F_a(t)=\frac{n_a(t)}{M},\qquad
\widehat F_b(t)=\frac{n_b(t)}{M},\qquad
\widehat S(t)=1-\widehat F_a(t)-\widehat F_b(t).
\end{equation}
In Figure~\ref{fig:observables}, the estimated contraction probability
$\widehat F_a(t)$ and survival probability $\widehat S(t)$ 
\eqref{eq:empirical-incidence} are plotted for three attraction strengths
$\kappa$. Their time dependence describes the accumulation of contraction
events and the fraction of trajectories that have reached neither
observation boundary by time $t$. Numerically unfinished trajectories are treated as described
in Section~\ref{sec:sampling}.

To describe the timing of contraction among clouds that contract by time $T$,
we define the conditional distribution $G_a(t)$:
\begin{align}
G_a(t)&=\frac{F_a(t)}{F_a(T)},\qquad 0\le t\le T,\quad F_a(T)>0,
\label{eq:conditional-time}\\
\bar\tau&=\E[\min(\tau_a,\tau_b,T)]=\int_0^T S(t)\,dt,
\label{eq:mean-observation-time}
\end{align}
where the mean observation duration
$\bar\tau$ measures the average time until either observation level or the
horizon is reached. For a specified group $I$ containing $k$ labelled particles, its centre
$\bar X_I$ and spread $R_I$ are given by
\begin{equation}\label{eq:group-spread}
\bar X_I=\frac1k\sum_{i\in I}X^i,\qquad
R_I=\frac12\sum_{i\in I}|X^i-\bar X_I|^2.
\end{equation}
The root-mean-square distance $r_{\mathrm{rms},I}$ from the group centre
provides a geometric measure of its size:
\begin{equation}\label{eq:group-rms}
r_{\mathrm{rms},I}=\sqrt{\frac1k\sum_{i\in I}|X^i-\bar X_I|^2}
=\sqrt{\frac{2R_I}{k}}.
\end{equation}
The lower and upper observation levels $a_I$ and $b_I$ specify contraction
and expansion of this group. The solver records which level $R_I$ reaches
first and when. To compare groups of different sizes, one option is to apply
the same observation thresholds to the normalized spread
$R_I/(k-1)$. Taking these thresholds to be $a/(N-1)$
and $b/(N-1)$ gives
\begin{equation}\label{eq:group-levels}
a_I=a\frac{k-1}{N-1},\qquad b_I=b\frac{k-1}{N-1}.
\end{equation}
The factor $k-1$ accounts for removal of the group centre. The corresponding
root-mean-square radii at contraction and expansion are
\begin{equation}\label{eq:group-radii}
r_{\mathrm{in},I}=\sqrt{\frac{2a_I}{k}},\qquad
r_{\mathrm{out},I}=\sqrt{\frac{2b_I}{k}}.
\end{equation}

The shape of a group $I$ containing $k$ particles is described
by its second-moment tensor about the centre $\bar X_I$
\eqref{eq:group-spread}:
\begin{equation}\label{eq:shape-tensor}
Q_I=\frac1k\sum_{i\in I}
(X^i-\bar X_I)(X^i-\bar X_I)^{\mathsf T}.
\end{equation}
The orthonormal eigenvectors $e_{I,j}$ define the principal
directions, and the eigenvalues $\lambda_{I,j}$ give the
mean-square particle distances along them:
\begin{equation}\label{eq:shape-eigenvalues}
Q_I e_{I,j}=\lambda_{I,j}e_{I,j},\qquad
\lambda_{I,j}=\frac1k\sum_{i\in I}
\bigl[e_{I,j}^{\mathsf T}(X^i-\bar X_I)\bigr]^2,
\qquad
\lambda_{I,1}\ge\cdots\ge\lambda_{I,d}\ge0.
\end{equation}
For positive spread $R_I>0$ \eqref{eq:group-spread}, define
the fractions of the total mean-square extent along these
directions:
\begin{equation}\label{eq:shape-fractions}
q_{I,j}=\frac{\lambda_{I,j}}{\operatorname{tr}Q_I},
\qquad
\operatorname{tr}Q_I=\frac{2R_I}{k},
\qquad
q_{I,j}\ge0,\quad \sum_{j=1}^d q_{I,j}=1.
\end{equation}
Groups with the same spread $R_I$ have the same
$\operatorname{tr}Q_I$, but can have different eigenvalue
fractions $q_{I,j}$. In $d=3$, characteristic arrangements are
\begin{equation}\label{eq:shape-examples}
\begin{aligned}
q_{I,1}\simeq q_{I,2}\simeq q_{I,3}\simeq\tfrac13
&:\quad \text{comparable extent in all directions},\\
q_{I,1}\simeq1
&:\quad \text{elongated},\\
q_{I,3}\ll q_{I,2}\le q_{I,1}
&:\quad \text{approximately planar}.
\end{aligned}
\end{equation}
For $k=2$, the particles lie on a line and
$(q_{I,1},q_{I,2},q_{I,3})=(1,0,0)$. For $k=3$, they lie in a plane and $q_{I,3}=0$. The closest pair of particles is characterized by the minimum separation
\begin{equation}\label{eq:minimum-separation}
s_{\min}=\min_{1\le i<j\le N}|X^i-X^j|.
\end{equation}
A small $s_{\min}$ indicates a close pair, which can occur even when the full-cloud spread $R_t$ \eqref{eq:Rcom} is large.

\FloatBarrier

\subsection{Spatial domain and modified drift kernel}\label{sec:space}\label{sec:force-modification}

We simulate the particles in free space $\mathbb R^d$. A natural alternative
is to consider a periodic box $\Omega_L=[-L/2,L/2]^d$, where particles crossing one face re-enter through the opposite face. Although particle dynamics on a flat torus can be formulated rigorously, periodic boundaries require additional care in numerical simulations. In particular, computing pair displacements directly from wrapped coordinates can introduce artificial jumps in the calculated separations and interaction drift when particles cross a boundary. Furthermore, the Euclidean spread $R_t$ \eqref{eq:Rcom} computed from wrapped coordinates is bounded and does not represent unrestricted cloud expansion. We then simulate in free space $\mathbb R^d$, preserving the interaction law \eqref{eq:particles} and allowing unrestricted expansion until the observation time $T$ or a stopping level $a$ or $b$ \eqref{eq:stops} is reached.

The attraction in \eqref{eq:particles} grows to infinity as the
distance between two particles tends to zero. To integrate through such close
encounters between the particles, we replace each pair contribution to the drift at
separations below $\varepsilon>0$ by a term proportional to
the pair displacement. For the pair
displacement $r_{ij}$ and the original interaction kernel $K_0$, write
\begin{equation}\label{eq:relative-position}
r_{ij}=X^i-X^j,\qquad K_0(z)=\frac{z}{|z|^2},\qquad z\ne0.
\end{equation}
The selected modified kernel $K_\varepsilon$ and the resulting
drift coefficient $f_i(X)$ of particle $i$ are
\begin{equation}\label{eq:kernel}
K_\varepsilon(z)=\frac{z}{\max(|z|^2,\varepsilon^2)},\qquad
f_i(X)=-\frac{\kappa}{N}\sum_{j\ne i}K_\varepsilon(r_{ij}).
\end{equation}
The kernel $K_\varepsilon$ is continuous, has magnitude at most
$1/\varepsilon$, and equals $K_0$ for $|z|\ge\varepsilon$.
The pair contributions to the drift remain parallel to $r_{ij}$
and equal in magnitude with opposite directions. These properties motivate our choice: the change is confined
to separations below $\varepsilon$, and the modified drift is bounded.

\begin{figure}[htbp]\centering
\includegraphics[width=\linewidth]{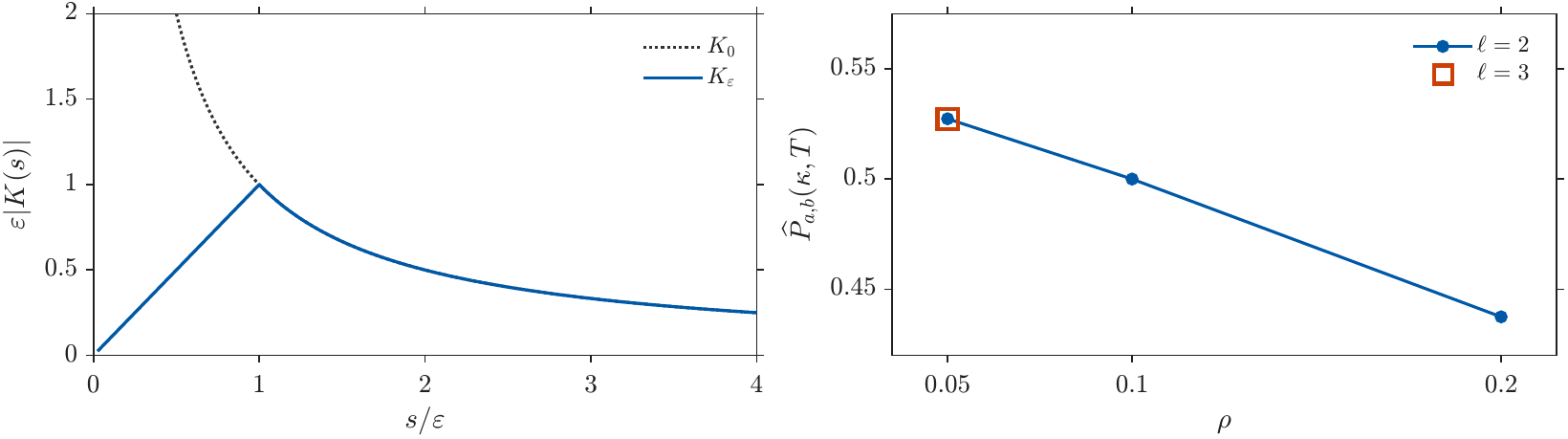}
\caption{Left: normalized kernel magnitudes \eqref{eq:normalized-kernels}.
Right: estimated probability $\widehat P_{a,b}(\kappa,T)$
\eqref{eq:Phatab} for the parameters \eqref{eq:force-example},
as a function of the modification-radius ratio $\rho$
\eqref{eq:epsilon-choice}. Circles: $\ell=2$; hollow square: $\ell=3$,
coincident with the circle at $\rho=0.05$.}
\label{fig:force}
\end{figure}

In Figure~\ref{fig:force}, left, the magnitudes of the original
and selected modified kernels are compared at pair separation $s$.
With $z=s/\varepsilon$ denoting the dimensionless separation in this plot,
\begin{equation}\label{eq:normalized-kernels}
\varepsilon|K_0(s)|=\frac1z,\qquad
\varepsilon|K_\varepsilon(s)|=\frac{z}{\max(z^2,1)}.
\end{equation}
Here the magnitudes depend only on $s=|r_{ij}|$. The two kernels
coincide for $s/\varepsilon\ge1$.

We specify the modification radius by the dimensionless ratio $\rho$,
using the lower spread level $a$ and particle number $N$:
\begin{equation}\label{eq:epsilon-choice}
\rho=\frac{\varepsilon}{2\sqrt{a/(N-1)}},\qquad
\varepsilon=2\rho\sqrt{\frac{a}{N-1}}.
\end{equation}
In Figure~\ref{fig:force}, right, the estimated probability
$\widehat P_{a,b}(\kappa,T)$ \eqref{eq:Phatab} of reaching $a$
before $b$ and by time $T$ is shown for
\begin{equation}\label{eq:force-example}
\begin{gathered}
N=20,\quad d=2,\quad \kappa=\frac{74}{19},\quad R_0=1,\\
a=0.05,\quad b=4,\quad T=2,\quad M=256.
\end{gathered}
\end{equation}
Each comparison uses the same initial coordinates and random seeds
for the $M$ trajectories. The time-refinement level $\ell$
\eqref{eq:refinement-level} is discussed in
Section~\ref{sec:time-integration}.
For $K_\varepsilon$ at $\ell=2$, increasing $\rho$ from $0.05$
to $0.20$ lowers the estimated probability
$\widehat P_{a,b}(\kappa,T)$ \eqref{eq:Phatab} from $135/256$
to $112/256$, a difference of $23/256\simeq0.08984$.
At $\rho=0.05$, both $\ell=2$ and $\ell=3$ give $135/256$.
The larger hollow square for $\ell=3$ surrounds the blue circle
for $\ell=2$ at the same coordinates. This comparison tests
time refinement at a fixed modification radius.

The modification of the drift $f_i(X)$ \eqref{eq:kernel}
changes the deterministic rate of evolution of the cloud
spread $R$ \eqref{eq:Rcom} by the nonnegative term
$D_\varepsilon(X)$:
\begin{equation}\label{eq:force-defect}
\begin{aligned}
dR&=[\delta+D_\varepsilon(X)]\,dt+2\sqrt R\,dW,\\
D_\varepsilon(X)&=\frac{\kappa}{N}\sum_{i<j}
\left(1-\frac{|r_{ij}|^2}{\max(|r_{ij}|^2,\varepsilon^2)}\right)\ge0.
\end{aligned}
\end{equation}
Here $\delta$ is the drift coefficient in \eqref{eq:BESQ}.
Each pair with $|r_{ij}|<\varepsilon$ reduces the attraction's
contribution to contraction, explaining the sensitivity to $\varepsilon$
in Figure~\ref{fig:force}.

The radius $\varepsilon$ is selected according to an error
tolerance for the required observable. For the probabilities $F_a(t)$
and $F_b(t)$ \eqref{eq:incidence}, define the drift-modification
error $E_{\rm drift}$ and its permitted value $e_{\rm drift}$ by
\begin{equation}\label{eq:force-tolerance}
E_{\rm drift}:=\max_{c\in\{a,b\}}\sup_{0\le t\le T}
|F_c^{(\varepsilon)}(t)-F_c^{(0)}(t)|\le e_{\rm drift}.
\end{equation}
The superscripts denote the modified and original interactions.
For example, $e_{\rm drift}=0.01$ permits a difference of one
percentage point in either probability at any $t\in[0,T]$.

A sufficient condition can be obtained from close-pair encounters.
Define the observation end time $\tau$ and the first time
$\sigma_\varepsilon$ at which the minimum separation $s_{\min}(t)$
\eqref{eq:minimum-separation} reaches $\varepsilon$:
\begin{equation}\label{eq:force-stops}
\tau=\min(\tau_a,\tau_b,T),\qquad
\sigma_\varepsilon=\inf\{t\ge0:s_{\min}(t)\le\varepsilon\}.
\end{equation}
Assume that the original particle process is well defined until $\tau$.
Starting both systems at the same coordinates and using the same
Brownian motions gives identical positions until
$\sigma_\varepsilon$. Consequently,
\begin{equation}\label{eq:force-prob-bound}
E_{\rm drift}\le\Prob(\sigma_\varepsilon\le\tau).
\end{equation}
For $N=2$, the separation is $2\sqrt R$ \eqref{eq:pairspread}.
Choosing
\begin{equation}\label{eq:pair-cutoff-condition}
\varepsilon<2\sqrt a
\end{equation}
therefore preserves the original drift throughout $a\le R\le b$,
and gives identical first-arrival probabilities for the two continuous
particle systems.

For $N>2$, two particles can approach each other within $\varepsilon$
while the cloud spread remains $R>a$. Record whether
$s_{\min}(t)\le\varepsilon$ \eqref{eq:minimum-separation}
occurs before the observation ends at $\tau$ \eqref{eq:force-stops}.
The fraction of trajectories with such an encounter estimates
the probability \eqref{eq:force-prob-bound}.
If its upper confidence limit is below $e_{\rm drift}$,
the drift-modification error satisfies \eqref{eq:force-tolerance}
at that confidence level, provided encounters are detected
accurately. Check detection by repeating the calculation
with smaller time steps. A complementary check is to decrease $\varepsilon$ and compare
the probabilities $F_a(t),F_b(t)$ \eqref{eq:incidence}.
Their changes should be assessed together with time-step
errors and sampling uncertainty, as described in
Section~\ref{sec:sampling}.

For the example \eqref{eq:force-example}, the selected radius
corresponds to $\rho=0.05$ \eqref{eq:epsilon-choice}.
For a new parameter set, one would choose $\varepsilon$ by comparing
the required observables at successively smaller radii,
with time-step errors and sampling uncertainty assessed
at each radius. When accuracy relative to the original
interaction is required, \eqref{eq:force-prob-bound} is used 
to check the tolerance $e_{\rm drift}$ \eqref{eq:force-tolerance}.

\FloatBarrier

\subsection{Time integration and competing scales}\label{sec:time-integration}

The drift $f_i(X)$ \eqref{eq:kernel} determines the deterministic
position increment $f_i(X)h$ over a short time step $h$. Collect
the positions and drift coefficients into vectors in $\mathbb R^{dN}$, where $d$
is the spatial dimension and $N$ the particle number:
\begin{equation}\label{eq:configuration-drift}
X=(X^1,\ldots,X^N),\qquad f(X)=(f_1(X),\ldots,f_N(X)).
\end{equation}
Let $X_n$ approximate the configuration at time $t_n$, and let $h$ be the
next step duration. The stochastic Heun method first predicts a new
configuration $X^*$ using the current drift. It then averages the drift
at the current and predicted configurations:
\begin{equation}\label{eq:heun}
\begin{aligned}
X^*&=X_n+h f(X_n)+\sqrt2\,\Delta W_n,\\
X_{n+1}&=X_n+\frac h2[f(X_n)+f(X^*)]+\sqrt2\,\Delta W_n,\\
t_{n+1}&=t_n+h,\qquad \Delta W_n\sim\mathcal N(0,hI_{dN}).
\end{aligned}
\end{equation}
Here $I_{dN}$ is the identity matrix: the $dN$ components of the Brownian
increment $\Delta W_n$ are independent, each with variance $h$.
Both drift evaluations use the pair interactions \eqref{eq:kernel}.
The same Brownian increment enters both stages of the step.

To choose $h$, consider the relative motion of particles $i$ and $j$.
Their current separation and the root-mean-square relative Brownian
displacement during a step are, respectively,
\begin{equation}\label{eq:relative-noise}
s_{ij}=|X^i-X^j|,\qquad
\sqrt{\E|\sqrt2(\Delta W^i-\Delta W^j)|^2}=\sqrt{4dh}.
\end{equation}
The relative displacement predicted by their current drifts is
\begin{equation}\label{eq:relative-drift-step}
h\,|f_i(X)-f_j(X)|.
\end{equation}
For each particle pair, we control the relative Brownian and drift
displacements \eqref{eq:relative-noise}--\eqref{eq:relative-drift-step}
as fractions of the length $\max(s_{ij},\varepsilon)$. This length is the
pair separation outside the modified-drift region and the modification
radius inside it.

Define the squared local length scale $q_{ij}$ and its minimum $q_{\min}$
over all pairs by
\begin{equation}\label{eq:local-length}
q_{ij}=\max(s_{ij}^2,\varepsilon^2),\qquad
q_{\min}=\min_{i<j}q_{ij}.
\end{equation}
The local rate $\Lambda$ measures how rapidly the combined drift can change
with particle displacement. It is obtained by summing bounds on the
derivatives of the pair kernel at the current configuration:
\begin{equation}\label{eq:force-rate}
\Lambda=\frac{2\kappa}{N}\max_i\sum_{j\ne i}q_{ij}^{-1}.
\end{equation}
A local time scale for the deterministic motion is of the order of $1/\Lambda$.

\renewcommand{\topfraction}{0.9}
\renewcommand{\bottomfraction}{0.9}
\renewcommand{\textfraction}{0.08}
\renewcommand{\floatpagefraction}{0.75}
The time step is restricted by the Brownian displacement, the relative
drift displacement and the variation of the drift. A common refinement
factor is specified by the nonnegative integer level
\begin{equation}\label{eq:refinement-level}
\ell\in\{0,1,2,\ldots\}.
\end{equation}
At the base refinement level $\ell=0$, the dimensionless
coefficients $c_B,c_F>0$ specify the permitted fractions
of the separation scale $\sqrt{q_{ij}}$
\eqref{eq:local-length} for the relative Brownian and drift
displacements \eqref{eq:relative-noise}--\eqref{eq:relative-drift-step}.
The coefficient $c_L>0$ limits the step duration relative
to the local drift time scale $1/\Lambda$ \eqref{eq:force-rate},
through $h\Lambda\le c_L$.
Multiplying the resulting step bounds by $2^{-\ell}$ gives
\begin{equation}\label{eq:step-bounds}
h_B=2^{-\ell}\frac{c_B^2q_{\min}}{4d},\qquad
h_F=2^{-\ell}c_F\min_{i<j}\frac{\sqrt{q_{ij}}}{|f_i-f_j|},\qquad
h_L=2^{-\ell}\frac{c_L}{\Lambda}.
\end{equation}
Here $q_{ij},q_{\min}$ are the squared separation scales
\eqref{eq:local-length}, $f_i$ is the drift \eqref{eq:kernel}, and
$\Lambda$ is the drift-variation rate \eqref{eq:force-rate}.
For every pair, $h\le h_B$ and $h\le h_F$ imply
\begin{equation}\label{eq:displacement-fractions}
\frac{\sqrt{4dh}}{\sqrt{q_{ij}}}\le c_B2^{-\ell/2},\qquad
\frac{h|f_i-f_j|}{\sqrt{q_{ij}}}\le c_F2^{-\ell}.
\end{equation}
These conditions limit the root-mean-square relative Brownian
displacement and the displacement due to the current drift.
The condition $h\le h_L$ limits the dimensionless product $h\Lambda$.
If $f_i=f_j$, the corresponding ratio in $h_F$
\eqref{eq:step-bounds} is assigned the value $+\infty$;
the remaining pairs still contribute to the minimum.
If $\Lambda=0$, set $h_L=+\infty$.
The denominator $4d$ in $h_B$ is positive for $d\ge2$. The bound $h_B$ \eqref{eq:step-bounds} limits the
root-mean-square relative Brownian displacement $\sqrt{4dh}$
\eqref{eq:relative-noise}. In an individual step, the
displacement $|\sqrt2(\Delta W^i-\Delta W^j)|$ can exceed
this value.

Near the lower observation level $a_I$ of a group $I$, the spread
$R_I$ \eqref{eq:group-spread} requires an additional step restriction.
With dimensionless parameter $\eta>0$, we use
\begin{equation}\label{eq:boundary-bound}
h_{a,I}=2^{-\ell}\eta^2
\left[a_I+\left(\sqrt{R_I}-\sqrt{a_I}\right)^2\right].
\end{equation}
As $R_I$ approaches $a_I$, this bound decreases to the positive value
$2^{-\ell}\eta^2a_I$. It is imposed for each group whose first exit
has not yet been recorded. Given a maximum-step parameter $h_{\max}>0$
and observation time $T$, the next step satisfies
\begin{equation}\label{eq:combined-step}
0<h\le h_{\rm lim}:=\min\left\{2^{-\ell}h_{\max},h_B,h_F,h_L,
\min_{I\ \mathrm{awaiting\ an\ exit}}h_{a,I},T-t_n\right\}.
\end{equation}
The minimum over groups is omitted when this additional restriction
is disabled.

At fixed particle positions and control parameters, increasing $\ell$
by one halves every bound \eqref{eq:step-bounds} and
\eqref{eq:boundary-bound}, together with $2^{-\ell}h_{\max}$.
At $\ell=2,3$, these bounds are respectively $1/4$ and $1/8$ of
their values at $\ell=0$. The remaining time $T-t_n$ can further
limit $h$. This common scaling permits a systematic test of time
resolution by comparing the same observables at successive values
of $\ell$.

\begin{figure}[htbp]\centering
\includegraphics[width=\linewidth]{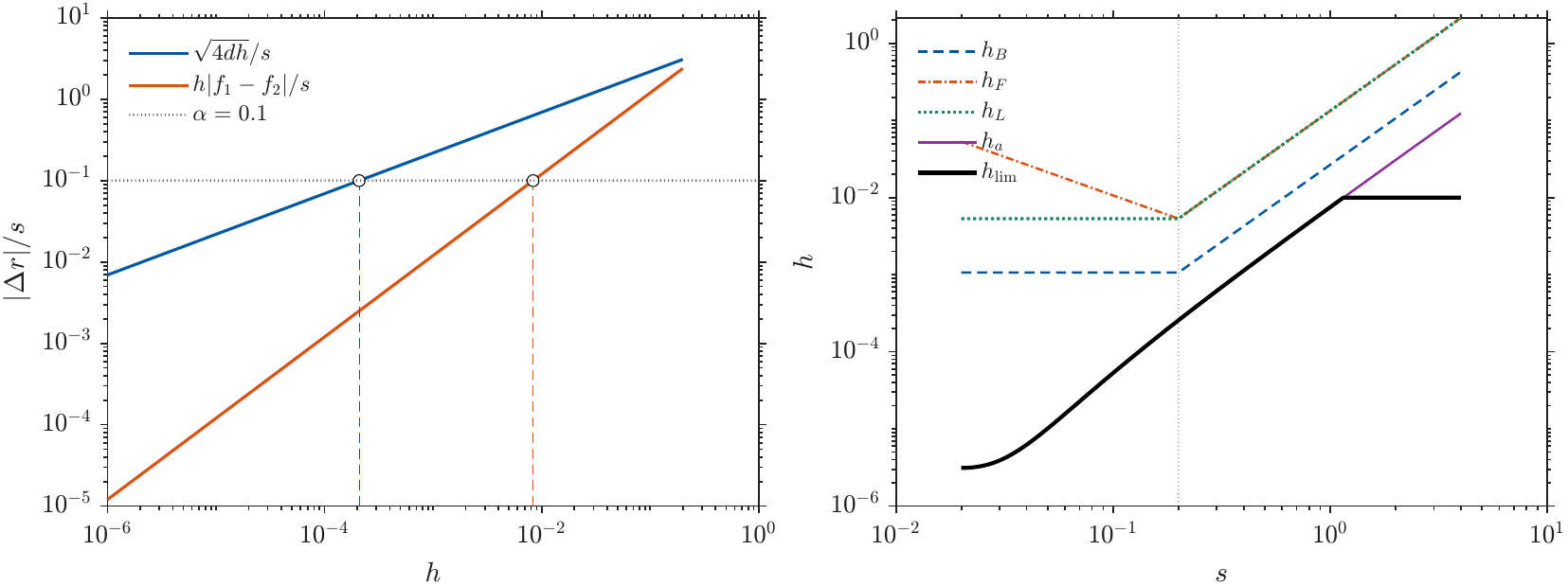}
\caption{Step selection for \eqref{eq:scale-example}.
Left: relative displacement fractions at $s=0.5$; intersections
with $\alpha=0.1$ give \eqref{eq:illustrative-step}.
Right: bounds \eqref{eq:step-bounds}, \eqref{eq:boundary-bound}
and their minimum $h_{\rm lim}$ \eqref{eq:combined-step},
with the remaining observation time omitted.}
\label{fig:scales}
\end{figure}

The step restrictions are illustrated for two particles with
\begin{equation}\label{eq:scale-example}
\begin{gathered}
N=2,\quad d=3,\quad\kappa=3,\quad\varepsilon=0.2,\quad a=10^{-4},\\
c_B=c_F=c_L=0.8,\quad\eta=0.25,\quad h_{\max}=0.02,\quad\ell=1.
\end{gathered}
\end{equation}
In Figure~\ref{fig:scales}, left, the Brownian and drift displacement
fractions \eqref{eq:displacement-fractions} are plotted against $h$
at separation $s=0.5$. Requiring each fraction to be at most
$\alpha=0.1$ gives
\begin{equation}\label{eq:illustrative-step}
h\le\frac{\alpha^2s^2}{4d},\qquad
h\le\frac{\alpha s}{|f_1-f_2|}.
\end{equation}
The intersections with the horizontal line give these two bounds;
the smaller, Brownian bound determines the permissible step.
Reducing the permitted displacement fraction from $\alpha$
to $\alpha/2$ reduces the Brownian step bound
\eqref{eq:illustrative-step} by a factor of four and the
drift step bound by a factor of two.
In this illustration, both displacement fractions are
limited to $\alpha=0.1$. In the solver, their respective
limits are $c_B2^{-\ell/2}$ and $c_F2^{-\ell}$
\eqref{eq:displacement-fractions}.

In Figure~\ref{fig:scales}, right, the step bounds
$h_B,h_F,h_L$ \eqref{eq:step-bounds} and $h_a$
\eqref{eq:boundary-bound} are plotted against the pair separation $s$.
For $N=2$, $R=s^2/4$ \eqref{eq:pairspread}, so $R=a$ corresponds
to $s=2\sqrt a=0.02$. The black curve is their minimum together
with $2^{-\ell}h_{\max}$, as in \eqref{eq:combined-step}, before
the remaining time $T-t_n$ is imposed. It coincides with $h_a$ for
$s\lesssim1.15$ and with the maximum-step bound at larger separations:
\begin{equation}\label{eq:scale-plateau}
2^{-\ell}h_{\max}=0.01.
\end{equation}
The vertical dotted line marks the modification radius
$s=\varepsilon=0.2$ \eqref{eq:scale-example}. For $s<\varepsilon$,
$h_B$ and $h_L$ are constant and $h_F$ increases as $s$ decreases;
the smaller bound $h_a$ continues to determine the step.

If a Brownian increment has already been generated for a duration $h$
and the step must be shortened, that increment is divided conditionally.
For two equal subintervals, use
\begin{equation}\label{eq:brownian-subdivision}
\Delta W_1=\frac{\Delta W}{2}+\sqrt{\frac h4}\,Z,\qquad
\Delta W_2=\Delta W-\Delta W_1,\qquad
Z\sim\mathcal N(0,I_{dN}).
\end{equation}
The Gaussian vector $Z$ is independent of the previously generated
increments. Both increments are saved, including the one for the
later subinterval. Their sum is $\Delta W$, and their conditional
distribution gives the Brownian position at the midpoint
\cite{RN,SS}. The same construction is used whenever further
subdivision is required.
\FloatBarrier

\subsection{First-passage detection}\label{sec:first-passage}

The probabilities $F_a(t),F_b(t)$ \eqref{eq:incidence} concern the
first arrival of a continuous trajectory at $R=a$ or $R=b$.
A simulation records particle positions at discrete times. A path
can cross an observation level between two recorded positions and
return before the next observation. Testing only those positions
can therefore miss the first arrival.

\begin{figure}[htbp]\centering
\includegraphics[width=\linewidth]{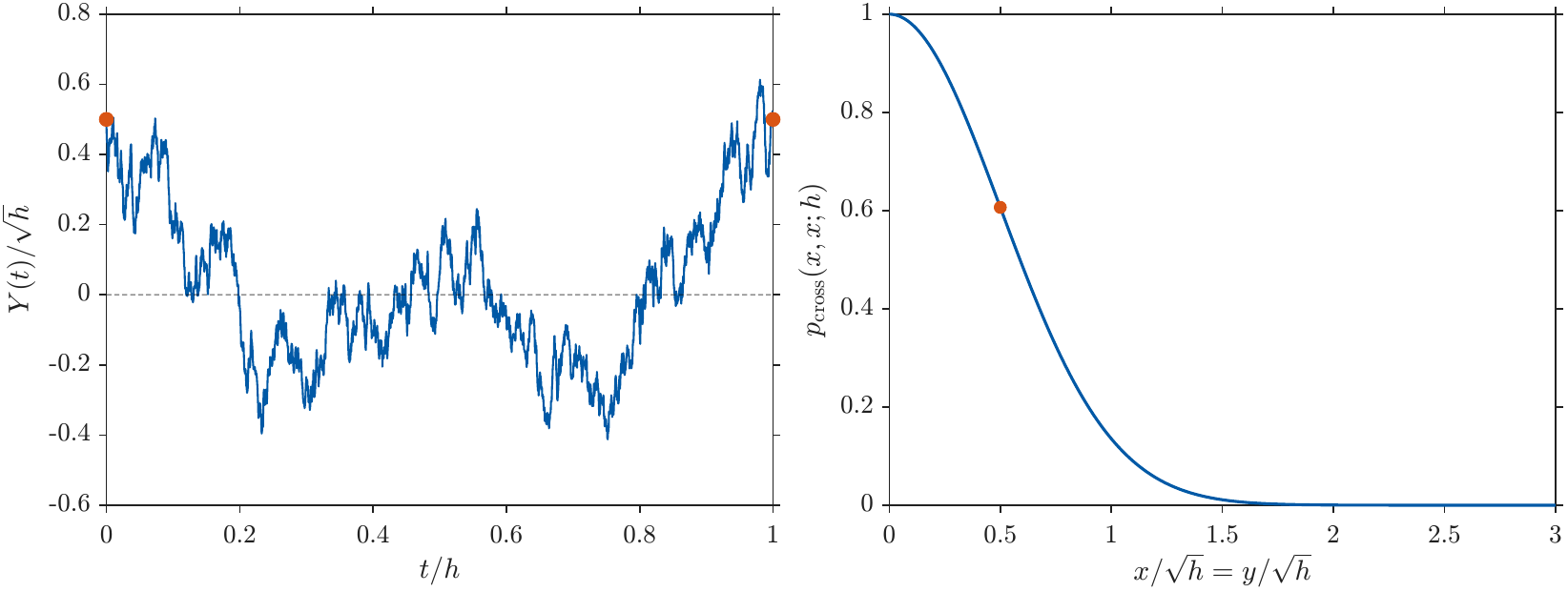}
\caption{Crossings between recorded positions.
Left: a selected trajectory with $Y(0)=Y(1)=1/2$ that crosses
$Y=0$ at $0<t<1$. Right: crossing probability
$p_{\rm cross}$ \eqref{eq:bridge-equal}; the marked point has $u=1/2$.}
\label{fig:crossings}
\end{figure}

For standard one-dimensional Brownian motion $Y(t)$, consider a
step of duration $h$ with positive endpoint locations $x,y$:
\begin{equation}\label{eq:bridge-endpoints}
dY=dW,\qquad Y(0)=x>0,\qquad Y(h)=y>0.
\end{equation}
Conditional on these endpoints, the probability of reaching
the boundary $Y=0$ during the step is
\begin{equation}\label{eq:bridge-cross}
p_{\rm cross}(x,y;h):=
\Prob\!\left(\min_{0\le t\le h}Y(t)\le0\mid Y(0)=x,Y(h)=y\right)
=\exp(-2xy/h).
\end{equation}
This conditional path is termed a Brownian bridge. For equal
endpoint locations, its crossing probability depends on the
ratio of that location to $\sqrt h$:
\begin{equation}\label{eq:bridge-equal}
x=y=u\sqrt h,\qquad
p_{\rm cross}(u\sqrt h,u\sqrt h;h)=e^{-2u^2},\qquad u>0.
\end{equation}
In particular,
\begin{equation}\label{eq:bridge-examples}
\begin{aligned}
x=y=\tfrac12\sqrt h&:\quad p_{\rm cross}=e^{-1/2}\simeq0.607,\\
x=y=\sqrt h&:\quad p_{\rm cross}=e^{-2}\simeq0.135,\\
x=y=2\sqrt h&:\quad p_{\rm cross}=e^{-8}\simeq0.000335.
\end{aligned}
\end{equation}
In Figure~\ref{fig:crossings}, left, a trajectory with
$Y(0)=Y(1)=1/2$ is selected to illustrate a crossing of $Y=0$
at $0<t<1$. In the right panel, $p_{\rm cross}$
\eqref{eq:bridge-equal} is plotted against $u=x/\sqrt h=y/\sqrt h$.

For the cloud spread $R$ \eqref{eq:Rcom}, the corresponding
distance scale follows by applying the change of variable
$Y_R=\sqrt R$ to \eqref{eq:force-defect}:
\begin{equation}\label{eq:sqrt-spread}
Y_R=\sqrt R,\qquad
dY_R=\frac{\delta+D_\varepsilon(X)-1}{2Y_R}\,dt+dW,
\qquad R>0.
\end{equation}
The Brownian increment of $Y_R$ has variance $h$ over a step of
duration $h$. This identifies $\sqrt h$ as the scale on which
the detection levels should be adjusted. The drift in
\eqref{eq:sqrt-spread} also affects first arrivals, so the
adjustment is calibrated for the particle equations.

Let $\beta\ge0$ be the dimensionless coefficient of the level
shift. At the current and updated particle positions, record
the first event satisfying
\begin{equation}\label{eq:shift}
\begin{aligned}
Y_R\le\sqrt a+\beta\sqrt h&:\quad\text{contraction},\\
Y_R\ge\sqrt b-\beta\sqrt h&:\quad\text{expansion}.
\end{aligned}
\end{equation}
The observation of that cloud ends at the recorded event.
For $\beta=0$, these tests require $R\le a$ or $R\ge b$.
For $\beta>0$, an event can also be recorded inside $a<R<b$,
within a distance $\beta\sqrt h$ of the corresponding boundary in $Y_R$.
The earlier detection compensates approximately for arrivals
between recorded positions. The two detection levels must satisfy
\begin{equation}\label{eq:ordered-shifts}
2\beta\sqrt h<\sqrt b-\sqrt a.
\end{equation}
For each observed group $I$, use $Y_R=\sqrt{R_I}$ and its levels
$a_I,b_I$ \eqref{eq:group-spread}--\eqref{eq:group-levels}.
Observations of other groups continue until their own events or $T$.

For Euler integration with a fixed step, Gobet and Menozzi
\cite{GM} established a boundary correction with coefficient
approximately $0.5826$. Under suitable smoothness assumptions and
with nonzero diffusion normal to the boundary, shifting the boundary inward by this coefficient
times the normal Brownian displacement scale cancels the leading
error in expectations evaluated at the first exit. For the
variable-step Heun method \eqref{eq:heun}, we select $\beta$
by comparing particle simulations with two-particle first-arrival
probabilities.

For initial spread $R(0)=r$, denote the probabilities of reaching
the lower and upper observation levels first, by time $t$, by
\begin{equation}\label{eq:pair-U}
\begin{aligned}
U_a(t,r)&=\Prob(\tau_a\le t,\ \tau_a<\tau_b\mid R(0)=r),\\
U_b(t,r)&=\Prob(\tau_b\le t,\ \tau_b<\tau_a\mid R(0)=r).
\end{aligned}
\end{equation}
For $N=2$ and kernel $K_\varepsilon$ \eqref{eq:kernel},
both probabilities satisfy the backward equation
\begin{equation}\label{eq:modified-pair-pde}
\partial_t U_c=2r\,\partial_{rr}U_c+
\left[d-\frac{2\kappa r}{\max(4r,\varepsilon^2)}\right]\partial_r U_c,
\qquad a<r<b,\quad c\in\{a,b\},
\end{equation}
with initial and boundary conditions
\begin{equation}\label{eq:modified-pair-data}
\begin{aligned}
U_a(0,r)&=U_b(0,r)=0,\qquad a<r<b,\\
U_a(t,a)&=1,\quad U_a(t,b)=0,\qquad
U_b(t,a)=0,\quad U_b(t,b)=1,\quad t>0.
\end{aligned}
\end{equation}
Problem \eqref{eq:modified-pair-pde}--\eqref{eq:modified-pair-data}
is solved on the entire interval $a<r<b$, from $t=0$ to $T$.
Evaluating the solution at $r=R_0$ gives $U_a(t,R_0)$ and
$U_b(t,R_0)$ for comparison with the estimates
$\widehat F_a(t),\widehat F_b(t)$ \eqref{eq:empirical-incidence}.
For fixed $d,\kappa,\varepsilon,a,b,T$, we solve
\eqref{eq:modified-pair-pde}--\eqref{eq:modified-pair-data}
once. The resulting probabilities $U_a(t,R_0),U_b(t,R_0)$
\eqref{eq:pair-U} are used to assess particle simulations
at different refinement levels $\ell$ and trajectory counts $M$.

To select the coefficient $\beta$ in the first-arrival
detection conditions \eqref{eq:shift}, we compared simulation
results with the probabilities $U_a,U_b$ \eqref{eq:pair-U}
for the following parameters:
\begin{equation}\label{eq:detector-calibration}
\begin{gathered}
N=2,\quad d=3,\quad\kappa=3,\quad R_0=1,\quad
\varepsilon=0.2,\quad a=10^{-4},\quad b=4,\quad T=2,\\
M=32768,\quad\ell=1,\quad\eta=0.25,\quad
c_B=c_F=c_L=0.8,\quad h_{\max}=0.02.
\end{gathered}
\end{equation}
Using the same initial coordinates and Brownian motions, we compared
the tests \eqref{eq:shift} at $\beta=0$ and $\beta=0.4$.
Define the largest observed discrepancies at eight comparison times by
\begin{equation}\label{eq:observed-error}
\begin{aligned}
E_c&=\max_{j=1,\ldots,8}
\left|\widehat F_c(t_j)-U_c(t_j,R_0)\right|,\qquad c\in\{a,b\},\\
t_j&=\frac{jT}{8},\qquad E_{\max}=\max(E_a,E_b).
\end{aligned}
\end{equation}
The expansion discrepancy $E_b$ decreased from $0.03079$ at
$\beta=0$ to $0.00973$ at $\beta=0.4$. These values include
sampling uncertainty and the numerical error of the backward-equation
solution. We use the first-arrival detection conditions \eqref{eq:shift} with
\begin{equation}\label{eq:chosen-beta}
\beta=0.4,
\end{equation}
and assess their accuracy together with time integration by refinement.
\FloatBarrier

\subsection{Consistency under parameter refinement}\label{sec:refinement}

Fix the particle number $N$, spatial dimension $d$, attraction strength
$\kappa$ and initial positions $x_0^i$ \eqref{eq:particles}.
Also fix the observation levels $a,b$, time $T$ \eqref{eq:stops}
and modification radius $\varepsilon$ \eqref{eq:epsilon-choice}.
Time refinement then changes only the level $\ell$
\eqref{eq:refinement-level} and the associated bounds
\eqref{eq:step-bounds}--\eqref{eq:combined-step}.

For each initial state, compute a trajectory at two successive
levels using the same Brownian motions. The increments over a coarse
interval equal the sum of the increments over its finer subintervals,
as in \eqref{eq:brownian-subdivision}. Such trajectories form a
matched pair: their numerical time resolutions differ while their
initial positions and random motion are held fixed.

At a comparison time $t$, let $I_m^{\rm fine}(t)$ and
$I_m^{\rm coarse}(t)$ be the event indicators for trajectory $m$.
For contraction, each indicator is one when $\tau_a\le t$ and
$\tau_a<\tau_b$ in the corresponding numerical trajectory, and
zero otherwise. Define the difference of paired outcomes by
\begin{equation}\label{eq:paired-indicator}
D_m(t)=I_m^{\rm fine}(t)-I_m^{\rm coarse}(t).
\end{equation}
For $M$ independent trajectory pairs, the estimated probability
change $\widehat\Delta(t)$ and its estimated standard error are
\begin{equation}\label{eq:paired-se}
\widehat\Delta(t)=\frac1M\sum_{m=1}^M D_m(t),\qquad
\operatorname{se}(\widehat\Delta(t))=
\sqrt{\frac{\sum_{m=1}^M[D_m(t)-\widehat\Delta(t)]^2}{M(M-1)}}.
\end{equation}
The same calculation applies to the expansion and survival event
indicators associated with $F_b(t)$ \eqref{eq:incidence} and
$S(t)$ \eqref{eq:survival}. For the conditional contraction-time
distribution $G_a(t)$ \eqref{eq:conditional-time}, uncertainty
must instead be assessed for the ratio of estimated probabilities,
retaining the dependence between its numerator and denominator.

Let $e_{\rm time}>0$ be the permitted change in a probability at a
specified comparison time. A pointwise normal-approximation check is
\begin{equation}\label{eq:time-tolerance}
|\widehat\Delta(t)|+1.96\operatorname{se}(\widehat\Delta(t))
\le e_{\rm time}.
\end{equation}
This assesses consistency between the two numerical resolutions.
A further refinement level tests whether that consistency persists.
When few paired outcomes differ, confidence intervals based on the
discrete paired counts should be used. In particular, zero observed
differences remain compatible with a positive probability of a rare
difference. Simultaneous accuracy statements over several times or
parameter sets require confidence intervals that account for those
multiple comparisons.

\begin{figure}[htbp]\centering
\includegraphics[width=\linewidth]{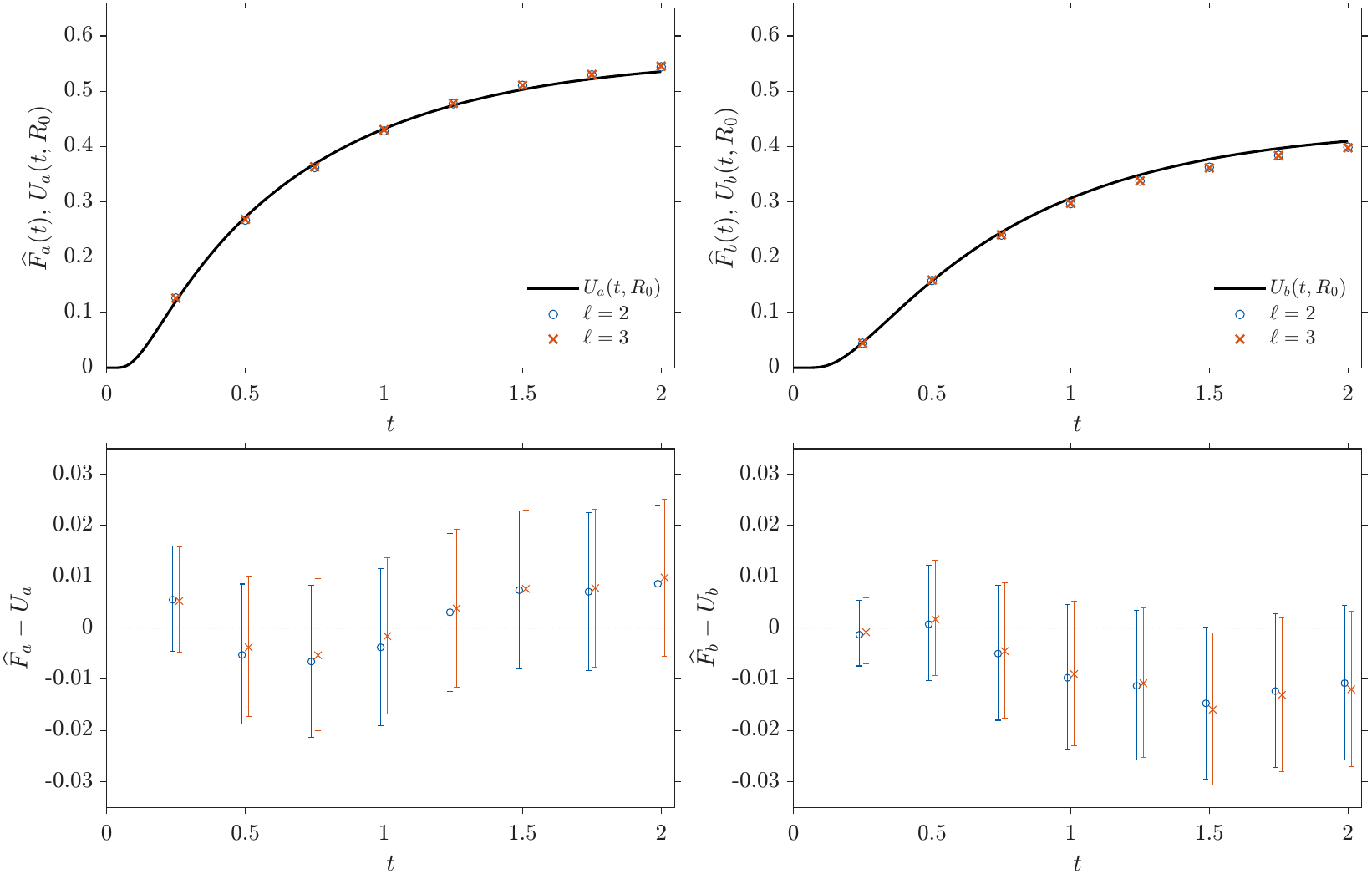}
\caption{Time refinement for \eqref{eq:refinement-pair-example}.
Top: simulated probabilities $\widehat F_a,\widehat F_b$
\eqref{eq:empirical-incidence} at $\ell=2,3$ and solutions
$U_a,U_b$ of \eqref{eq:modified-pair-pde}--\eqref{eq:modified-pair-data}.
Bottom: simulation-minus-solution differences with pointwise 95\%
binomial confidence intervals.}
\label{fig:time-refinement}
\end{figure}

In Figure~\ref{fig:time-refinement}, the estimated contraction and
expansion probabilities $\widehat F_a(t),\widehat F_b(t)$
\eqref{eq:empirical-incidence} at $\ell=2,3$ are compared with
$U_a(t,R_0),U_b(t,R_0)$ \eqref{eq:pair-U} for
\begin{equation}\label{eq:refinement-pair-example}
\begin{gathered}
N=2,\quad d=3,\quad\kappa=4,\quad R_0=1,\\
a=0.05,\quad b=4,\quad T=2,\quad\rho=0.05,\quad M=4096.
\end{gathered}
\end{equation}
The black curves are obtained from the single backward problem
\eqref{eq:modified-pair-pde}--\eqref{eq:modified-pair-data} on
$a<r<b$. Its coefficients are smooth for these parameters, and
$U_a(t,R_0),U_b(t,R_0)$ are smooth for $t>0$.

The backward problem is discretised by finite differences in
$\log r$ and implicit Euler integration in time. Let $n_r$ denote
the number of equally spaced base nodes in $\log r$, and $n_t$
the number of base time intervals. The spatial grid also contains
$r=R_0$; the time grid has smaller intervals near $t=0$ and includes
the times at which results are recorded. Increasing the base
resolution gives
\begin{equation}\label{eq:refinement-pde-grid}
\begin{gathered}
(n_r,n_t):\ (513,8192)\longrightarrow(1025,16384),\\
\max_{\substack{c\in\{a,b\}\\ j=0,\ldots,400}}
\left|U_c^{(1025,16384)}(jT/400,R_0)
-U_c^{(513,8192)}(jT/400,R_0)\right|<3.6\times10^{-5}.
\end{gathered}
\end{equation}
The superscripts specify the backward-equation grid resolution.
The 401 evaluation times $jT/400$ specify the displayed curves;
the integration uses the intervening nonuniform time steps.

In the lower panels of Figure~\ref{fig:time-refinement}, the differences
$\widehat F_a(t)-U_a(t,R_0)$ and
$\widehat F_b(t)-U_b(t,R_0)$ are shown with pointwise 95\%
binomial confidence intervals for the simulated probabilities.
At $T=2$, the absolute change from $\ell=2$ to $\ell=3$ is
$5/4096\simeq0.00122$ for both probabilities, while their
sampling standard errors are approximately $0.0078$.
The shared Brownian motions correlate the sampling fluctuations
at the two levels. Close agreement between the simulation curves
can therefore coexist with a common discrepancy from the
backward-equation solution. Refinement differences and sampling
uncertainty must both be considered when selecting a time resolution.

\begin{figure}[htbp]\centering
\includegraphics[width=\linewidth]{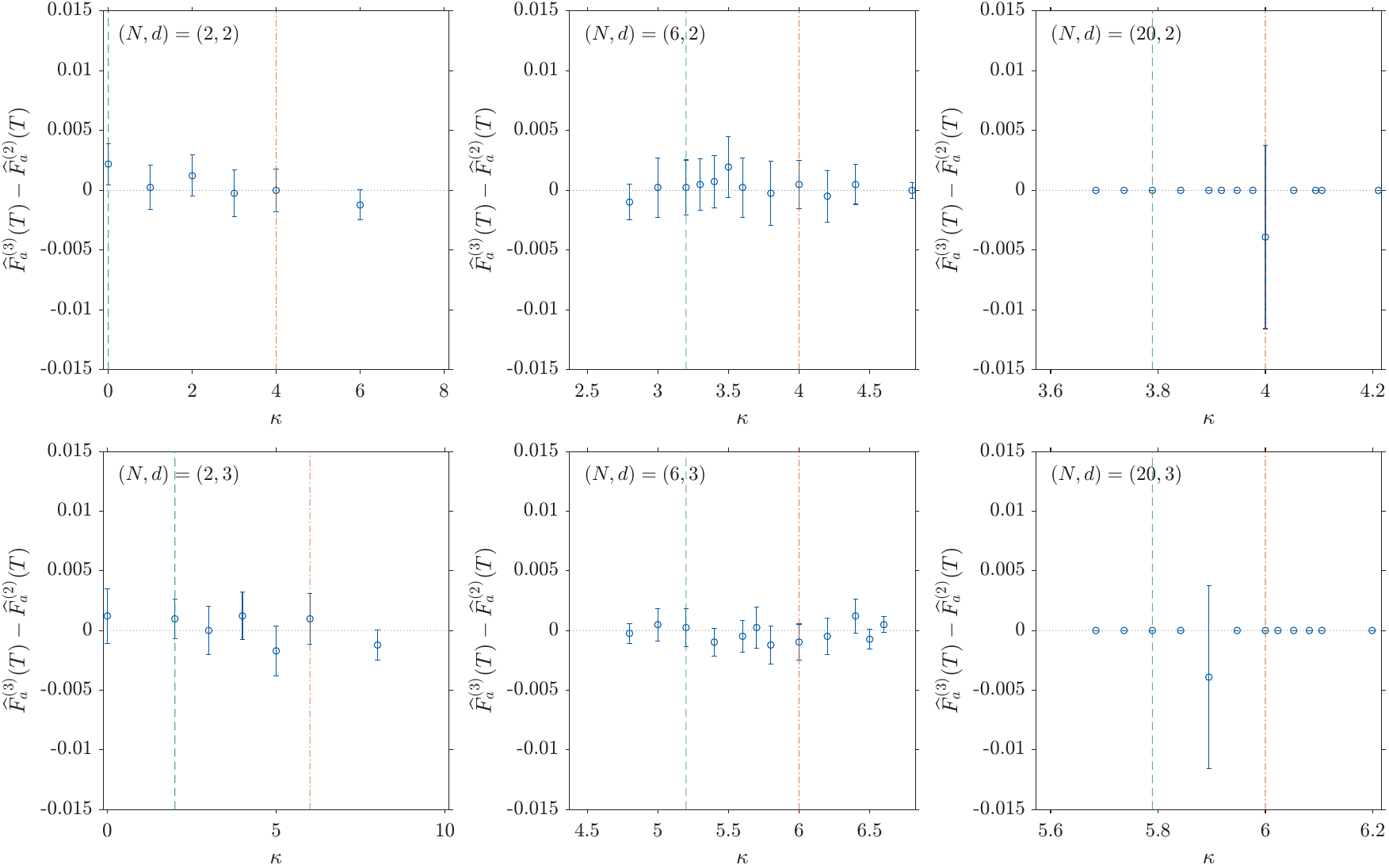}
\caption{Change in contraction probability $\widehat\Delta(T)$
\eqref{eq:paired-contraction} from $\ell=2$ to $\ell=3$.
Bars: $\pm1.96\operatorname{se}(\widehat\Delta)$ \eqref{eq:paired-se}.
Vertical lines: $\kappa_\star$ (dashed) and $\kappa_{\star\star}$
(dash-dotted) \eqref{eq:critical}.}
\label{fig:paired-refinement}
\end{figure}

The corresponding change in contraction probability at time $T$ is
\begin{equation}\label{eq:paired-contraction}
\widehat\Delta(T)=\widehat F_a^{(3)}(T)-\widehat F_a^{(2)}(T),
\end{equation}
where the superscripts denote the refinement level $\ell$.
In Figure~\ref{fig:paired-refinement}, $\widehat\Delta(T)$
\eqref{eq:paired-contraction} is plotted against $\kappa$ for
$N=2,6,20$ in spatial dimensions $d=2,3$.
The observation levels $a,b$, time $T$ and ratio $\rho$ are
those in \eqref{eq:refinement-pair-example}.
Each point uses $M=4096$ completed trajectory pairs for $N=2,6$,
or $M=256$ for $N=20$. The bars have half-width
$1.96\operatorname{se}(\widehat\Delta)$ \eqref{eq:paired-se}.
All displayed absolute changes are at most $1/256\simeq0.00391$.
For $N=20$, most paired event counts agree exactly; the smaller
ensemble provides less information about rare discrepancies.

The drift-modification tolerance $e_{\rm drift}$
\eqref{eq:force-tolerance}, refinement tolerance $e_{\rm time}$
\eqref{eq:time-tolerance} and sampling uncertainty concern distinct
sources of error. They should be assessed together for each reported
probability. Passage-time and shape statistics require their own
comparisons and tolerances. Changes in $a,b,T$ specify a different
observed event and are examined separately from numerical refinement.
\FloatBarrier

\subsection{Sampling precision and computational cost}\label{sec:sampling}

For $M$ independent trajectories, the estimate $\widehat F_a(t)$
\eqref{eq:empirical-incidence} has sampling standard error
\begin{equation}\label{eq:sampling-se}
\operatorname{se}(\widehat F_a(t))
=\sqrt{\frac{F_a(t)[1-F_a(t)]}{M}}\le\frac1{2\sqrt M}.
\end{equation}
The same expression applies to the expansion probability $F_b(t)$.
Near $F_a(t)=1/2$, an approximate pointwise 95\% interval with
half-width $0.01$ requires $M\simeq9604$.
Wilson or exact binomial intervals should be used when the counts
are small or the estimated probability is near zero or one; they
also quantify uncertainty when all simulated outcomes agree.

Independence refers to separate particle-system trajectories.
Subsets of one trajectory share particle motions, so their event
counts can be dependent. The two numerical resolutions of a matched
trajectory also share Brownian motions. Their probability difference
is assessed using \eqref{eq:paired-se}.

\begin{figure}[htbp]\centering
\includegraphics[width=\linewidth]{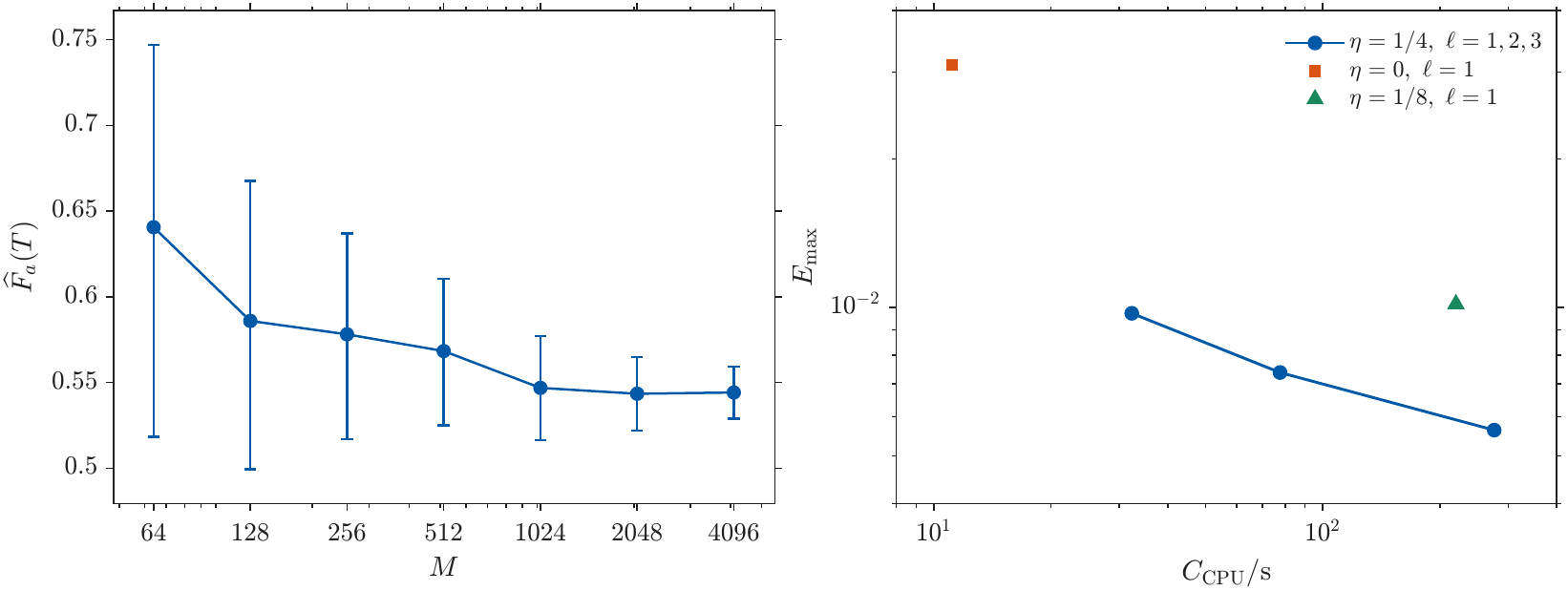}
\caption{Left: contraction estimate $\widehat F_a(T)$
\eqref{eq:empirical-incidence} versus trajectory count $M$, with
95\% Wilson intervals. Right: maximum discrepancy $E_{\max}$
\eqref{eq:observed-error} versus total CPU time $C_{\rm CPU}$
for the two-particle calibration \eqref{eq:detector-calibration}.}
\label{fig:cost}
\end{figure}

In Figure~\ref{fig:cost}, left, the estimate $\widehat F_a(T)$
\eqref{eq:empirical-incidence} is calculated from the first
$M=64,128,\ldots,4096$ trajectories of
\eqref{eq:refinement-pair-example} at $\ell=2$.
The pointwise 95\% Wilson intervals narrow as $M$ increases.
The estimates at successive values of $M$ share trajectories.

For the computing-cost comparison, $C_{\rm CPU}$ denotes the
total processor time, in seconds, used to calculate all $M$
trajectories in one calibration setting. In Figure~\ref{fig:cost},
right, the maximum probability discrepancy $E_{\max}$
\eqref{eq:observed-error} is plotted against $C_{\rm CPU}$ for
the physical parameters and $M=32768$ trajectories 
\eqref{eq:detector-calibration}, with $\beta=0.4$.
At $\ell=1$, imposing the lower-level step bound
\eqref{eq:boundary-bound} with $\eta=0.25$ reduces
$E_{\max}$ from $0.03105$ to $0.00973$. The plotted value
$\eta=0$ denotes omission of this bound.
Reducing $\eta$ to $0.125$ gives $E_{\max}=0.01016$ at greater
computing cost. At fixed $\eta=0.25$, increasing $\ell$ from
$1$ to $2$ and $3$ gives $E_{\max}=0.00738$ and $0.00564$,
respectively. These discrepancies include sampling and
backward-equation errors as well as particle discretisation error.

Incomplete calculations produce a separate uncertainty in the
event count. Suppose $M$ trajectories were requested and $m_a$
have been confirmed to satisfy
\begin{equation}\label{eq:counted-contraction}
\tau_a\le T,\qquad\tau_a<\tau_b.
\end{equation}
If $u$ trajectories still have unknown outcomes, the final contraction
count lies between $m_a$ and $m_a+u$. The completed-ensemble estimate
must therefore satisfy
\begin{equation}\label{eq:incomplete-bounds}
\frac{m_a}{M}\le\widehat F_a(T)\le\frac{m_a+u}{M}.
\end{equation}
The interval \eqref{eq:incomplete-bounds} accounts for the
unknown outcomes of unfinished calculations. Sampling uncertainty
due to the finite trajectory count $M$ is assessed separately.
A trajectory simulated to $T$ without reaching either observation
level is complete and has a known outcome.
An interrupted calculation is continued from its saved particle
positions and simulation time, using the saved random-number
generator state and any Brownian increments already generated
for subsequent steps.

\FloatBarrier

\subsection{Algorithm, user controls and practical choices}\label{sec:algorithm}

The algorithm combines free-space coordinates, the modified drift
$f_i(X)$ \eqref{eq:kernel}, the Heun step \eqref{eq:heun},
the step bounds \eqref{eq:combined-step} and the event tests
\eqref{eq:shift}. Brownian increments are retained under subdivision
by \eqref{eq:brownian-subdivision}. Each observed group has its own
first-exit record, and saved numerical states permit continuation
of an interrupted trajectory.

\noindent\textbf{User controls.}
The physical and observation parameters define the problem. The
numerical parameters determine its approximation and must be checked
for the requested probabilities, passage times and shape statistics.
\begin{description}
\item[Physical parameters and initial positions:]
particle number $N$, dimension $d$, attraction strength $\kappa$
and coordinates $x_0^i$ \eqref{eq:particles}. Calculate $R_0$
from \eqref{eq:Rcom}. Keep the initial coordinates fixed when
comparing numerical settings. For a study of collision thresholds,
include attraction strengths on both sides of
$\kappa_\star,\kappa_{\star\star}$ \eqref{eq:critical}.

\item[Observation levels, time and groups:]
$a,b,T$ \eqref{eq:stops} and designated groups $I$ with spreads
$R_I$ \eqref{eq:group-spread}. Choose $0<a<R_0<b$ and an
observation time $T$ appropriate to the event of interest.
The settings $R_0=1$, $a=0.05$, $b=4$, $T=2$ are used in
\eqref{eq:refinement-pair-example}. If group levels are scaled
by group size, use $a_I,b_I$ \eqref{eq:group-levels} and record
the actual initial spread $R_I(0)$. A group initially at or
beyond an observation level has an event at $t=0$.

\item[Drift-modification radius:]
$\varepsilon$, or equivalently $\rho$ \eqref{eq:epsilon-choice}.
For $N=2$, $\varepsilon<2\sqrt a$
\eqref{eq:pair-cutoff-condition} preserves the original drift
until the first exit. For $N>2$, start with $\rho=0.05$ and
compare $\rho/2$ and $\rho/4$, checking time resolution at each
radius. Assess changes in $F_a,F_b$ \eqref{eq:incidence} and
the requested time and shape statistics; use the encounter
bound \eqref{eq:force-prob-bound} when controlling error relative
to the original interaction. Smaller $\varepsilon$ permits
stronger drift at short separations and can increase computing cost.

\item[Overall time resolution:]
$h_{\max}$ \eqref{eq:combined-step} and
$\ell$ \eqref{eq:refinement-level}. For $R_0=1$, the settings
$h_{\max}=0.02$, $\ell=2$ provide a starting comparison with
$\ell=3$; continue to $\ell=4$ if the measured changes exceed
the chosen tolerance. Increasing $\ell$ by one halves the
refinement-dependent bounds \eqref{eq:combined-step}.
Reducing $h_{\max}$ specifically shortens the steps for which
$2^{-\ell}h_{\max}$ is the smallest bound.

\item[Displacement and drift-variation controls:]
$c_B,c_F,c_L$ \eqref{eq:step-bounds}. We use
$c_B=c_F=c_L=0.8$. These coefficients control the relative
Brownian displacement, relative drift displacement and product
$h\Lambda$, respectively. Halving $c_B$ divides $h_B$ by four;
halving $c_F$ or $c_L$ halves $h_F$ or $h_L$. For
a common refinement, $\ell$ can be varied, while an individual coefficient may be adjusted when testing
its particular restriction.

\item[Step restriction near contraction:]
$\eta$ \eqref{eq:boundary-bound}. We use $\eta=0.25$ and
compare $\eta=0.125$ when contraction probabilities or passage
times remain sensitive to step size. Halving $\eta$ divides
$h_{a,I}$ by four at fixed $R_I,a_I,\ell$. Figure~\ref{fig:cost}
shows the associated change in probability discrepancy and
computing cost for \eqref{eq:detector-calibration}.

\item[First-arrival detection:]
$\beta$ \eqref{eq:shift}. We use $\beta=0.4$
\eqref{eq:chosen-beta}. Check both $F_a(t)$ and $F_b(t)$
\eqref{eq:incidence} under time refinement, and compare with
$\beta=0$ when assessing the level shift. Choose $h$ so that
\eqref{eq:ordered-shifts} holds for every observed group.

\item[Trajectory count and random streams:]
$M$ independent trajectories, identified by a random seed
$s_{\rm rng}$ and trajectory index $m=1,\ldots,M$.
Use distinct streams for different trajectories and retain
each stream and its Brownian increments across continuation
and paired numerical comparisons. For a requested pointwise
95\% sampling half-width $e_{P,\mathrm{samp}}$, the conservative
normal approximation to \eqref{eq:sampling-se} gives
\begin{equation}\label{eq:sample-choice}
M\gtrsim\frac{1.96^2}{4e_{P,\mathrm{samp}}^2}.
\end{equation}
Thus $e_{P,\mathrm{samp}}=0.01$ gives $M\simeq9604$;
check the resulting binomial interval.
\end{description}

\noindent\textbf{Choice of operating settings.}
Specify the required probability tolerance $e_P$, the permitted
error $e_\tau$ in each reported passage-time quantile, and the
permitted error $e_Q$ in each chosen shape statistic, such as an
eigenvalue fraction $q_{I,j}$ \eqref{eq:shape-fractions}.
At fixed physical parameters and observation levels, first compare
time resolutions using the event tests \eqref{eq:shift}.
Then compare decreasing modification radii $\varepsilon$, with
time resolution checked at each radius. Finally, choose $M$ to
make sampling uncertainty consistent with the requested precision.
Record the changes and their uncertainty, using \eqref{eq:paired-se}
for paired event indicators. Accuracy for an unrestricted or
long-time event additionally requires comparisons at increasing
$b$ or $T$, as discussed after \eqref{eq:Pablimit}.

Implementation checks include equal-and-opposite pair drift
contributions, Brownian increment variance, invariance under a
common translation of the particle coordinates, two-particle
probabilities \eqref{eq:pair-U}, and agreement between an
uninterrupted trajectory and continuation from its saved state.

\begin{figure}[htbp]\centering
\includegraphics[width=\linewidth]{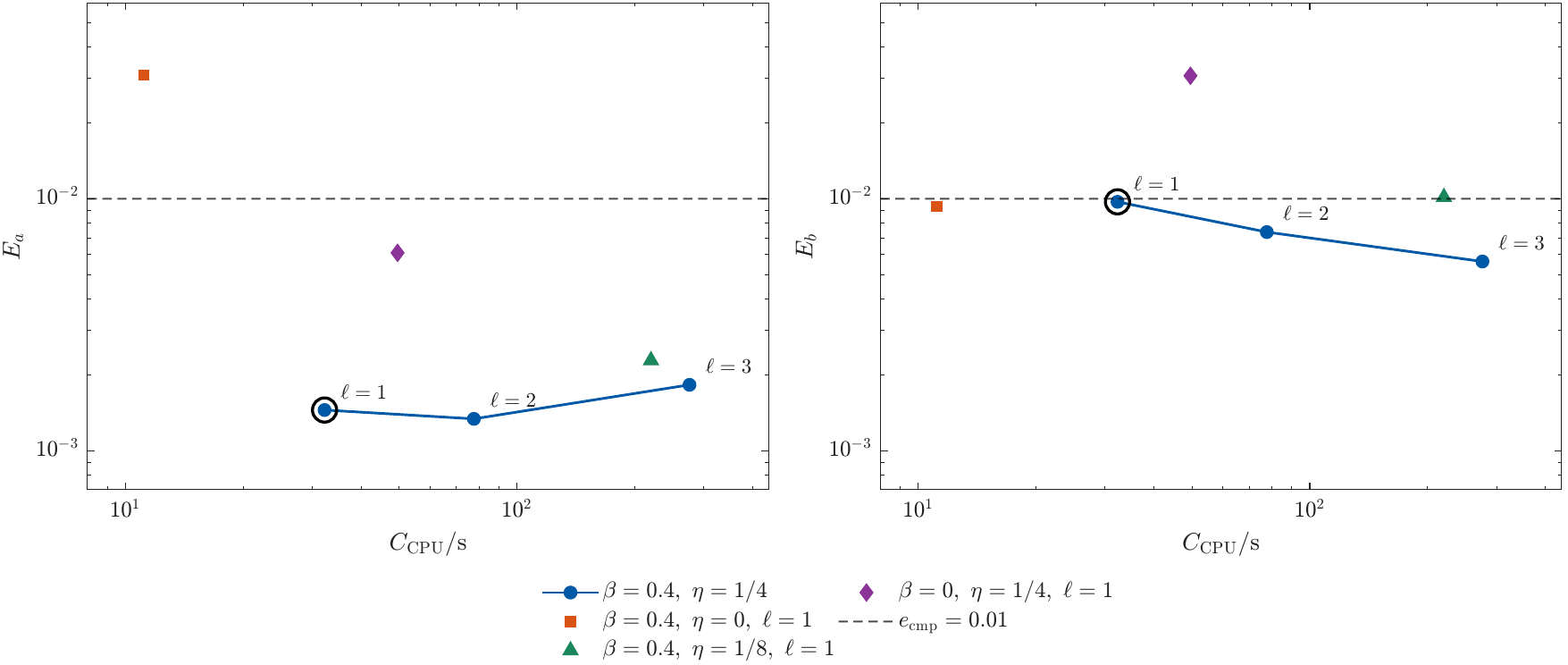}
\caption{Probability discrepancy versus computing cost for
\eqref{eq:detector-calibration}: $E_a$ (left) and $E_b$ (right)
\eqref{eq:observed-error}, against total CPU time $C_{\rm CPU}$.
The horizontal line is $e_{\rm cmp}=0.01$; the ring marks
the setting \eqref{eq:cost-choice}.}
\label{fig:accuracy-cost}
\end{figure}

In Figure~\ref{fig:accuracy-cost}, the contraction and expansion
discrepancies $E_a,E_b$ \eqref{eq:observed-error} are plotted
separately against total CPU time $C_{\rm CPU}$. Six numerical
settings use the physical parameters and trajectory count
\eqref{eq:detector-calibration}. They differ in refinement
level $\ell$, lower-level coefficient $\eta$ and shift
coefficient $\beta$. Connected points have $\ell=1,2,3$,
$\eta=1/4$ and $\beta=0.4$; the other settings are shown as
isolated points. The value $\eta=0$ denotes omission of
\eqref{eq:boundary-bound}.

For the comparison threshold $e_{\rm cmp}=0.01$, the least
costly tested setting with both $E_a,E_b<e_{\rm cmp}$ is
\begin{equation}\label{eq:cost-choice}
(\ell,\eta,\beta)=(1,1/4,0.4),\qquad
C_{\rm CPU}=32.27\,\mathrm{s}.
\end{equation}
This choice concerns the measured probability discrepancies at
the eight times \eqref{eq:observed-error}.
Assessment of an absolute probability tolerance also includes
sampling and backward-equation errors. Passage-time quantiles
require a separate comparison against their tolerance $e_\tau$.

\FloatBarrier

\noindent\textbf{Algorithm for each trajectory.}
\begin{enumerate}
\item Set $t=0$ and $X^i=x_0^i$. Initialise the trajectory's
random stream $(s_{\rm rng},m)$, saved Brownian increments and
group records. Calculate $R_I(0)$ \eqref{eq:group-spread}
and record any initial arrival at $a_I$ or $b_I$.
If every requested group has an event, proceed to step 6.

\item Evaluate the drift $f_i(X)$ \eqref{eq:kernel}, separations
$s_{ij}$ \eqref{eq:relative-noise}, rate $\Lambda$
\eqref{eq:force-rate} and the spreads $R_I$ of groups awaiting
an exit. Calculate $h_{\rm lim}$ \eqref{eq:combined-step}.

\item If no Brownian increment remains, generate one over a
duration $h_0=\min(h_{\max},T-t)$, with distribution
$\mathcal N(0,h_0I_{dN})$. Subdivide the next stored increment
by \eqref{eq:brownian-subdivision} until its duration $h$
satisfies $h\le h_{\rm lim}$ and the shifted levels are ordered
as in \eqref{eq:ordered-shifts} for every group still observed.
Retain both increments at each subdivision. Apply the event
tests \eqref{eq:shift} at the current coordinates using this
$h$, and record any first arrivals at time $t$.

\item If observations remain, advance all particle coordinates
by \eqref{eq:heun}, using the same increment in both stages.
Set $t\leftarrow t+h$, calculate the new group spreads, and
apply \eqref{eq:shift} again. Save the time and lower or upper
level for each newly recorded first arrival.

\item Save the requested coordinate and shape observations,
consume the used Brownian interval, and repeat from step 2.
Stop when every requested group has an event or $t=T$.
At $T$, record which groups have reached neither level.
Periodically save the coordinates, time, step-control state,
random-number generator state, pending Brownian increments
and accumulated observations. Resume an interrupted trajectory
from that state.

\item Save the trajectory identity, parameters and outcomes.
Retain an unfinished calculation for continuation with its
original random stream. Aggregate all $M$ intended trajectories
into $\widehat F_a,\widehat F_b,\widehat S$
\eqref{eq:empirical-incidence} and the requested time and shape
statistics. Report sampling intervals together with
\eqref{eq:incomplete-bounds} when outcomes remain undetermined.
\end{enumerate}
All input parameters and accuracy checks are saved with each trajectory.

\clearpage
\renewcommand{\topfraction}{0.9}
\renewcommand{\bottomfraction}{0.9}
\renewcommand{\textfraction}{0.08}
\renewcommand{\floatpagefraction}{0.75}
\section{Validation and computational cost}\label{sec:cpc-validation}

\subsection{Agreement with first-passage theory}

The first test concerns the probabilities $F_a(t),F_b(t)$
\eqref{eq:incidence} of first reaching the lower level $a$ or the upper
level $b$, respectively, by time $t$. For $N=2$ particles, the spread $R$ 
\eqref{eq:Rcom} determines their separation. 
The probabilities $U_a(t,R_0)$ and $U_b(t,R_0)$ \eqref{eq:pair-U}
are obtained from Problem~\eqref{eq:modified-pair-pde}--\eqref{eq:modified-pair-data},
whose drift coefficient is then the constant $\delta=d-\kappa/2$.
Comparison with these probabilities tests time integration and
first-passage detection for the particle model \eqref{eq:particles}.

\begin{figure}[htbp]\centering
\includegraphics[width=\linewidth]{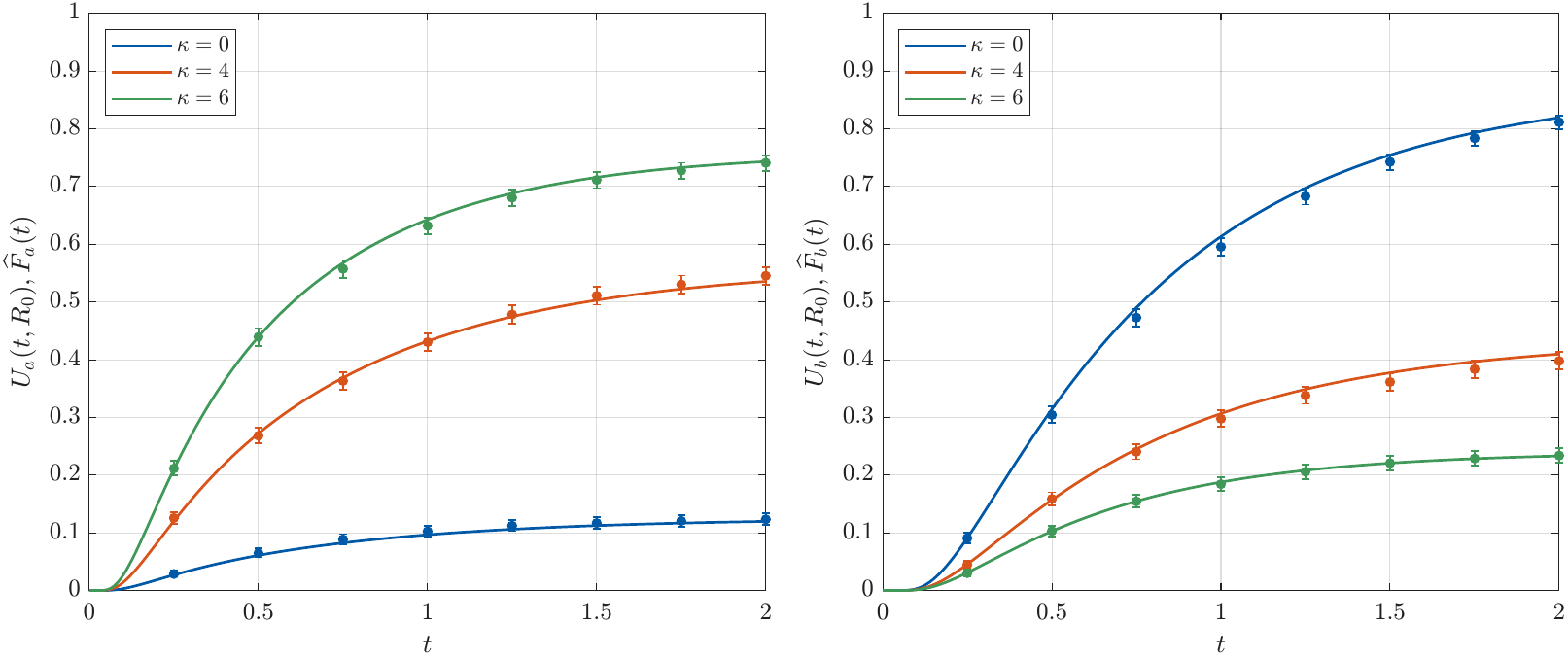}
\caption{Contraction and expansion probabilities for
\eqref{eq:cpc-passage-settings}. Symbols: $\widehat F_a,\widehat F_b$
\eqref{eq:empirical-incidence}; curves: $U_a,U_b$ \eqref{eq:pair-U},
calculated from \eqref{eq:modified-pair-pde}--\eqref{eq:modified-pair-data}.
Bars: pointwise 95\% binomial intervals.}
\label{fig:cpc-passage}
\end{figure}

In Figure~\ref{fig:cpc-passage}, the contraction and expansion fractions
$\widehat F_a(t),\widehat F_b(t)$ from \eqref{eq:empirical-incidence}
are compared with $U_a(t,R_0),U_b(t,R_0)$, calculated from
\eqref{eq:modified-pair-pde}--\eqref{eq:modified-pair-data}, for
\begin{equation}\label{eq:cpc-passage-settings}
N=2,\quad d=3,\quad R_0=1,\quad a=0.05,\quad b=4,\quad T=2,
\quad \kappa\in\{0,4,6\}.
\end{equation}
Each setting uses $M=4096$ independent trajectories, refinement level
$\ell=3$ \eqref{eq:refinement-level}, modification ratio $\rho=0.05$
\eqref{eq:epsilon-choice}, and coefficient $\beta=0.4$ in the
first-arrival detection conditions \eqref{eq:shift}. The three attraction strengths give Bessel dimensions
$\delta=3,1,0$, respectively. Thus the test includes predominantly
outward motion, competing inward and outward events, and strong contraction.

We solve the backward equation \eqref{eq:modified-pair-pde}, with
initial and boundary conditions \eqref{eq:modified-pair-data}, over
$a<r<b$ by finite differences in $y=\log r$ and implicit Euler time
integration. The plotted values are $U_a(t_j,R_0),U_b(t_j,R_0)$ at
the observation times
\begin{equation}\label{eq:cpc-output-times}
t_j=\frac{jT}{400}=0.005j,\qquad j=0,\ldots,400.
\end{equation}
For each $\kappa$ and numerical resolution, both probabilities are
advanced together from $t=0$ to $T$ and recorded at these times.

Let $n_r$ and $n_t$ denote the numbers of base spatial and temporal
intervals. The base nodes are
\begin{equation}\label{eq:cpc-pde-grids}
\begin{aligned}
y_i&=\log a+\frac{i}{n_r}\log\frac ba,\qquad i=0,\ldots,n_r,\\
\theta_n&=s\left[\left(1+\frac Ts\right)^{n/n_t}-1\right],\qquad
n=0,\ldots,n_t,\qquad s=\frac{\min(a,T)}{32}.
\end{aligned}
\end{equation}
The point $\log R_0$ is inserted into the spatial grid and the times
\eqref{eq:cpc-output-times} into the temporal grid. Write
$U_c^{[n_r,n_t]}$ for the numerical approximation to $U_c$ 
\eqref{eq:pair-U}, for $c=a,b$. The resolution comparison is
\begin{equation}\label{eq:cpc-pde-refinement}
(n_r,n_t)=(512,8192)\quad\longrightarrow\quad(1024,16384).
\end{equation}
For the parameters \eqref{eq:cpc-passage-settings}, the maximum
difference at the plotted times is
\begin{equation}\label{eq:cpc-pde-difference}
\max_{\substack{\kappa\in\{0,4,6\},\ c\in\{a,b\}\\0\le j\le400}}
\left|U_c^{[1024,16384]}(t_j,R_0)-U_c^{[512,8192]}(t_j,R_0)\right|
\approx6.7504\times10^{-5}.
\end{equation}
The difference \eqref{eq:cpc-pde-difference} measures sensitivity to
the spatial and temporal grids \eqref{eq:cpc-pde-grids}.
The solid curves use the finer resolution \eqref{eq:cpc-pde-refinement}. The simulation fractions
$\widehat F_a(t),\widehat F_b(t)$ \eqref{eq:empirical-incidence} in Figure~\ref{fig:cpc-passage} 
follow the time dependence of $U_a(t,R_0),U_b(t,R_0)$ 
calculated from \eqref{eq:modified-pair-pde}--\eqref{eq:modified-pair-data}.

\subsection{Accuracy and cost for interacting clouds}

For interacting clouds with $N>2$ particles, fix the particle number
$N$, spatial dimension $d$, attraction strength $\kappa$ and initial
positions $x_0^i$ \eqref{eq:particles}. We vary the time-refinement level $\ell$ 
\eqref{eq:refinement-level} or the drift-modification radius
$\varepsilon$ \eqref{eq:kernel}.
To compare attraction strengths between different particle numbers,
define the normalised attraction $\xi$ by
\begin{equation}\label{eq:cpc-xi}
\xi=\frac{\kappa-\kappa_\star(N)}
{\kappa_{\star\star}(N)-\kappa_\star(N)},\qquad
\kappa=2d-\frac{4(1-\xi)}{N-1}.
\end{equation}
Here $\kappa_\star(N)$ and $\kappa_{\star\star}(N)$ are the whole-cloud
critical values \eqref{eq:critical}. The midpoint $\xi=1/2$
corresponds to $\delta=1$ in \eqref{eq:BESQ}.

The additional tests use $(N,d)=(6,2),(6,3),(50,3),(100,3)$ at
$\xi=1/2$, with $M=256$ matched trajectories per setting. The initial
spread $R_0$, inner and outer levels $a,b$, and observation time $T$ are
those in \eqref{eq:cpc-passage-settings}. The baseline numerical settings are
\begin{equation}\label{eq:cpc-baseline}
\begin{gathered}
\ell=2,\qquad \varepsilon_0=0.1\sqrt{\frac{a}{N-1}},\qquad
h_{\max}=0.02,\\
c_B=c_F=c_L=0.8,\qquad \eta=0.25,\qquad \beta=0.4.
\end{gathered}
\end{equation}
The step-control coefficients $c_B,c_F,c_L$ and $\eta$ enter the
bounds \eqref{eq:step-bounds} and \eqref{eq:boundary-bound};
$h_{\max}$ limits the step in \eqref{eq:combined-step}, and $\beta$
specifies the first-arrival detection conditions \eqref{eq:shift}.
Three comparisons change one setting at a time: $\ell=3$,
$\varepsilon=\varepsilon_0/2$, or $\varepsilon=\varepsilon_0/4$.
Each trajectory is compared with its baseline calculation using the
same initial positions and Brownian motions, as described in
Section~\ref{sec:refinement}.

For a designated group $I$, let $\tau_{a,I}$ and $\tau_{b,I}$ be the
first times its spread $R_I$ \eqref{eq:group-spread} reaches the
levels $a_I,b_I$ \eqref{eq:group-levels}. For $c=a,b$, let $c'$ denote the other observation level.
The probability $F_{c,I}(t)$ of reaching $c_I$ before $c'_I$ and by
time $t$, and its simulation estimate $\widehat F_{c,I}(t)$, are
\begin{equation}\label{eq:cpc-subset-probability}
\begin{aligned}
F_{c,I}(t)&=\Prob(\tau_{c,I}\le t,\ \tau_{c,I}<\tau_{c',I}),\\
\widehat F_{c,I}(t)&=\frac1M\sum_{m=1}^M
\mathbf1_{\{\tau_{c,I}^{(m)}\le t,\ \tau_{c,I}^{(m)}<\tau_{c',I}^{(m)}\}}.
\end{aligned}
\end{equation}
In particular, $F_{a,I}$ is the contraction probability and $F_{b,I}$
the expansion probability for the designated group $I$.
The $M$ trajectories \eqref{eq:cpc-subset-probability} include
those reaching $b_I$ first or neither level by $T$.
The groups contain the first $k$ labelled particles. Their sizes are
$k=2,\ldots,6$ for $N=6$, and
$k=2,3,4,5,\lfloor N/4\rfloor,\lfloor N/2\rfloor,N-1,N$
for $N=50,100$. The plotted quantity is the change
\begin{equation}\label{eq:cpc-difference}
\Delta\widehat F_{a,I}(T)=
\widehat F_{a,I}^{\rm changed}(T)-\widehat F_{a,I}^{\rm baseline}(T).
\end{equation}

\begin{figure}[htbp]\centering
\includegraphics[width=0.9\linewidth]{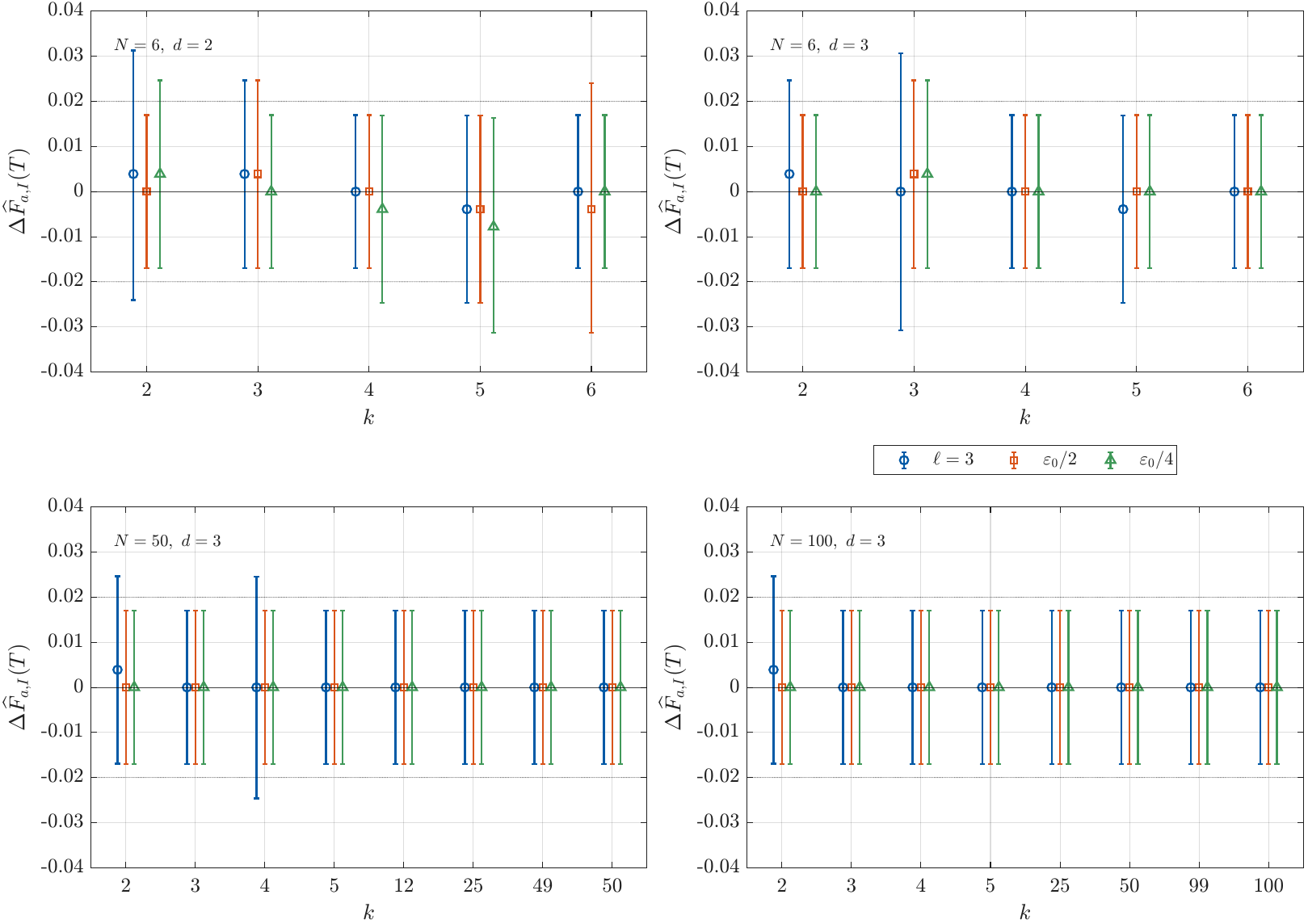}
\caption{Changes in subset contraction fraction
$\Delta\widehat F_{a,I}(T)$ \eqref{eq:cpc-difference} under time-step
and drift-modification-radius refinement. Bars: conservative pointwise
95\% intervals for $\Delta F_{a,I}(T)$ \eqref{eq:cpc-discordant};
dotted lines: $\pm0.02$.}
\label{fig:cpc-refinement}
\end{figure}

In Figure~\ref{fig:cpc-refinement}, the largest observed value of
$|\Delta\widehat F_{a,I}(T)|$ \eqref{eq:cpc-difference} is
$2/256=0.0078125$. To account for rare discrepancies, the uncertainty
intervals are formed from the two possible types of unequal paired
outcomes \eqref{eq:paired-indicator}. Here $D_m(T)$ is the indicator
of subset contraction under the changed parameters minus its indicator
under the baseline parameters, with the event
\eqref{eq:cpc-subset-probability}. Their probabilities and the
corresponding change in contraction probability are
\begin{equation}\label{eq:cpc-discordant}
p_+=\Prob(D_m=1),\qquad p_-=\Prob(D_m=-1),\qquad
\Delta F_{a,I}(T)=p_+-p_-.
\end{equation}
We construct separate exact 97.5\% binomial intervals for $p_+$ and
$p_-$. A lower bound for $\Delta F_{a,I}(T)$ is obtained by subtracting
the upper bound for $p_-$ from the lower bound for $p_+$; the upper
bound uses the opposite endpoints. This gives a conservative pointwise
95\% interval for $\Delta F_{a,I}(T)$ \eqref{eq:cpc-discordant}.
Of the 78 comparisons, 61 have their entire interval within
$[-0.02,0.02]$; the other 17 intervals extend beyond these limits.
The confidence statement applies separately to each comparison.
A statement covering all 78 comparisons together requires a joint
confidence bound.

Comparison of the contraction and expansion fractions
$\widehat F_{a,I}(t),\widehat F_{b,I}(t)$ 
\eqref{eq:cpc-subset-probability} at eight times
$t=0.25,0.50,\ldots,2$ gives a largest observed absolute change of
$3/256=0.01171875$. These observations extend the sensitivity check to
the passage-time distributions on this time grid. Accuracy of shape
statistics requires comparisons of the tensor $Q_I$ 
\eqref{eq:shape-tensor} and the particular statistic to be reported.

The elapsed computing time $t_{\rm comp}$ is the recorded duration,
in seconds, for which the computer executes one trajectory. If its
completion requires $J$ continuation segments with recorded durations
$d_1,\ldots,d_J$, then
\begin{equation}\label{eq:cpc-computing-time}
t_{\rm comp}=\sum_{j=1}^J d_j.
\end{equation}
The durations $d_j$ include numerical integration and associated data
recording. Waiting between scheduled jobs is accounted for separately.
The observation time $T$ specifies the simulated time interval;
$t_{\rm comp}$ measures the elapsed computer time required to obtain
the requested trajectory outcomes.

In Table~\ref{tab:cpc-cost}, the median and 90th percentile of the
elapsed computing time $t_{\rm comp}$ \eqref{eq:cpc-computing-time}
are reported for completed trajectories. $M$ denotes the
trajectory count. Each
trajectory used one software thread and continues until every requested
group has an outcome or the observation time $T$ was reached. Independent
trajectories ran concurrently. All entries used $\xi=1/2$ 
\eqref{eq:cpc-xi} and the numerical parameters \eqref{eq:cpc-baseline}.
For $N=100$, half of the 256 completed trajectories required at most
about 1235 seconds (20.6 minutes), and approximately 90\% required
at most 3605 seconds (60.1 minutes). The variation in $t_{\rm comp}$ reflects the simulated durations,
the small time steps needed during close encounters, and the processors
used. The calculations ran on Digital Research Alliance of Canada clusters with Intel Xeon 6972P
(Nibi), AMD EPYC 9655 (Fir), AMD EPYC 7532, 7543 and 9534 (Narval),
and AMD EPYC 9654 (Rorqual) processors. The timing summaries provide practical costs for these calculations. For $N=300$, the table
describes the 30 completed trajectories at $\xi=1/2$.

\begin{table}[htbp]\centering
\caption{Elapsed computing time $t_{\rm comp}$ 
\eqref{eq:cpc-computing-time} per completed trajectory at $\xi=1/2$.
$M$ is the number of completed trajectories.}
\label{tab:cpc-cost}
\begin{tabular}{rrr rr}
\toprule
$N$&$d$&$M$&Median $t_{\rm comp}$ (s)&90th percentile (s)\\
\midrule
6&2&256&0.46&2.34\\
6&3&256&0.33&2.99\\
50&3&256&80.95&217.18\\
100&3&256&1235.01&3605.00\\
300&3&30&53787.88&143551.75\\
\bottomrule
\end{tabular}
\end{table}

\FloatBarrier

\newpage
\section{Applications}\label{sec:cpc-applications}

\subsection{Influence of surrounding particles on a designated subset}

Within a six-particle cloud, $N=6$, consider the designated subset
$I=\{1,\ldots,k\}$, with $k=3$ in dimension $d=2$ and $k=4$ in
dimension $d=3$. Its contraction probability is $F_{a,I}(T)$
\eqref{eq:cpc-subset-probability}. We compare two initial arrangements
of the surrounding particles. A dimensionless factor $\gamma$ multiplies
their distances from the subset's initial centre $\bar X_I(0)$
\eqref{eq:group-spread}, while preserving their directions:
\begin{equation}\label{eq:cpc-outside-geometry}
X_i^{(\gamma)}(0)=
\begin{cases}
X_i^{(1)}(0),&i\in I,\\
\bar X_I(0)+\gamma\bigl(X_i^{(1)}(0)-\bar X_I(0)\bigr),&i\notin I,
\end{cases}
\qquad \gamma\in\{1,1.7\}.
\end{equation}
Thus $\gamma=1$ specifies the original configuration, and $\gamma=1.7$
increases each outside particle's distance from $\bar X_I(0)$ by 70\%.
This gives a substantial change of surrounding geometry; both resulting
initial whole-cloud spreads satisfy $a<R(0)<b$.
The subset coordinates, its initial spread $R_I(0)$ and its observation
levels $a_I,b_I$ \eqref{eq:group-levels} remain fixed.
The original whole-cloud spread is $R(0)=1$; the transformed coordinates
are used without rescaling as initial data for \eqref{eq:particles},
with the drift \eqref{eq:kernel}. Each configuration uses
$M=256$ independent trajectories at each normalised attraction
$\xi=0,1/2,1$ \eqref{eq:cpc-xi}, with $a=0.05$, $b=4$, $T=2$
and numerical settings \eqref{eq:cpc-baseline}.

\begin{figure}[htbp]\centering
\includegraphics[width=\linewidth,height=.82\textheight,keepaspectratio]{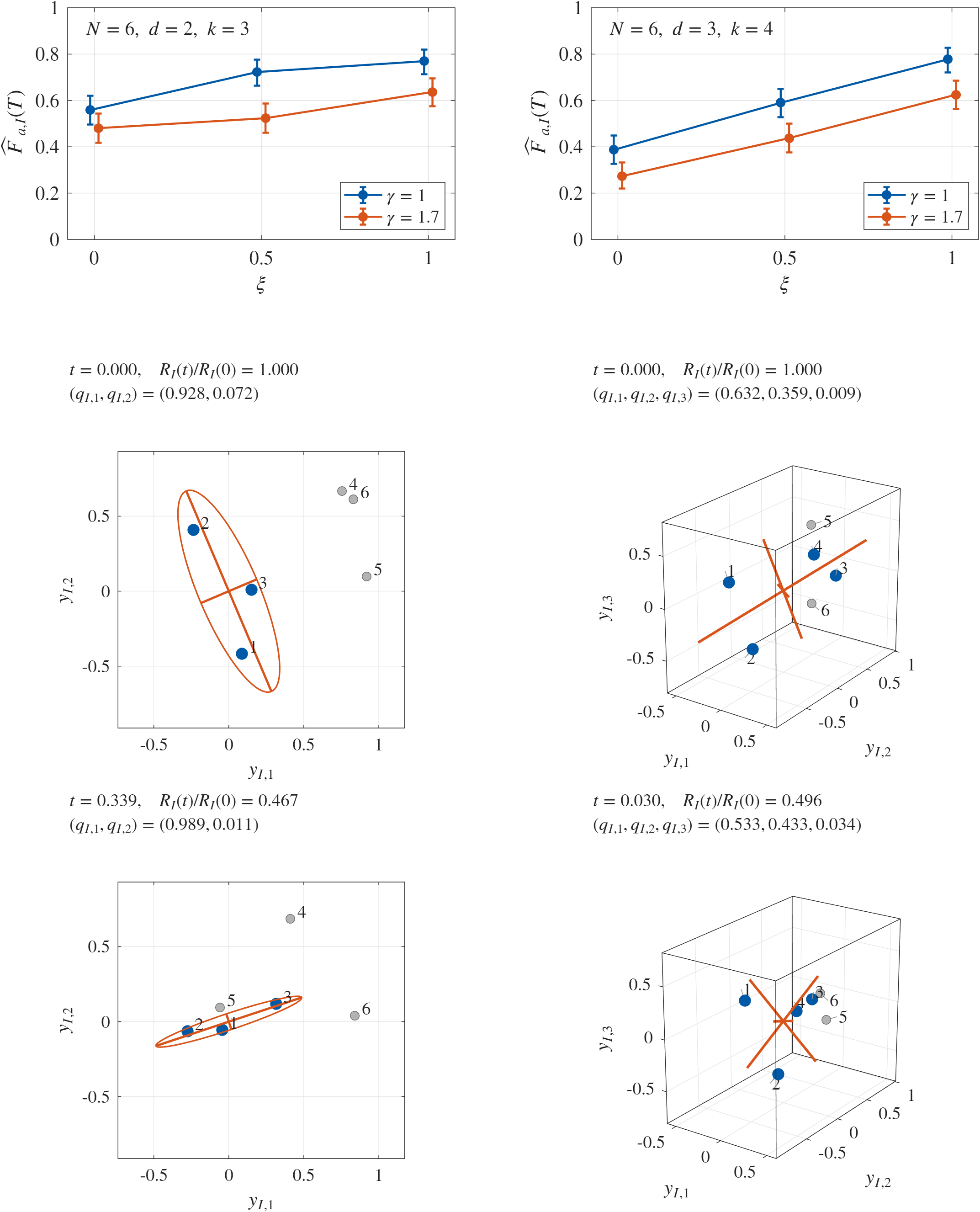}
\caption{Top: subset contraction fractions $\widehat F_{a,I}(T)$
\eqref{eq:cpc-subset-probability}, with 95\% binomial intervals.
Middle/bottom: initial/later configurations at $\xi=1/2$, $\gamma=1$,
in coordinates \eqref{eq:cpc-subset-centred}.
Blue points belong to $I$; grey points are the remaining particles.
Labels identify particles.
Orange markers have half-lengths $2\sqrt{\lambda_{I,j}}$
\eqref{eq:shape-eigenvalues}.}
\label{fig:cpc-subsets}
\end{figure}

In the upper panels of Figure~\ref{fig:cpc-subsets}, the simulated
contraction fractions $\widehat F_{a,I}(T)$ 
\eqref{eq:cpc-subset-probability} are lower for $\gamma=1.7$
at all six settings. The largest change occurs at $d=2$, $\xi=1/2$,
where the superscripts below specify $\gamma$:
\begin{equation}\label{eq:cpc-subset-result}
\widehat F_{a,I}^{(1)}(T)=\frac{185}{256},\qquad
\widehat F_{a,I}^{(1.7)}(T)=\frac{134}{256},\qquad
\widehat F_{a,I}^{(1.7)}(T)-\widehat F_{a,I}^{(1)}(T)\approx-0.1992.
\end{equation}
For the probability difference
$F_{a,I}^{(1.7)}(T)-F_{a,I}^{(1)}(T)$, a conservative pointwise
95\% confidence interval is $[-0.3321,-0.0605]$.
It is obtained by subtracting exact
97.5\% binomial intervals for the two independent ensembles.
The corresponding intervals exclude zero for four of the six settings.
The contraction probability $F_{a,I}(T)$
\eqref{eq:cpc-subset-probability} depends on both the time to reach
$a_I$ and competing first arrivals at $b_I$. The change in this
probability therefore combines these two effects.

For the drift kernel $K_\varepsilon$ \eqref{eq:kernel}, the
contribution of particles outside $I$ to the drift of particle
$i\in I$ is
\begin{equation}\label{eq:cpc-outside-force}
f_i^{\mathrm{out}}(X)
=-\frac{\kappa}{N}\sum_{j\notin I}K_\varepsilon(X_i-X_j).
\end{equation}
The contribution of $f_i^{\mathrm{out}}$
\eqref{eq:cpc-outside-force} to the deterministic rate of change
of the subset spread $R_I$ \eqref{eq:group-spread} is
\begin{equation}\label{eq:cpc-outside-spread}
A_I(X)=\sum_{i\in I}(X_i-\bar X_I)\cdot f_i^{\mathrm{out}}(X),
\qquad (\mathrm dR_I)_{\mathrm{out}}=A_I(X)\,\mathrm dt.
\end{equation}
Thus $A_I<0$ describes compression of the subset by the
surrounding particles, and $A_I>0$ describes expansion.
A drift common to all particles in $I$ translates their centre and
has zero contribution to $A_I$, since
$\sum_{i\in I}(X_i-\bar X_I)=0$. Changes in internal size arise from
the variation of the outside drift across the subset.

For the initial coordinates at $\xi=1/2$, direct evaluation of
\eqref{eq:cpc-outside-spread} gives
\begin{equation}\label{eq:cpc-outside-values}
\begin{array}{c c r r}
d&k&A_I(X^{(1)}(0))&A_I(X^{(1.7)}(0))\\ \hline
2&3&-0.42910&-0.17152\\
3&4&-3.21361&-1.42415
\end{array}.
\end{equation}
The outside drift initially compresses both subsets, and this
compression is weaker when the surrounding particles are farther
away. The weaker initial compression is consistent with the lower
contraction fractions $\widehat F_{a,I}(T)$
\eqref{eq:cpc-subset-probability} in Figure~\ref{fig:cpc-subsets}.
The drift contribution $A_I(X(t))$
\eqref{eq:cpc-outside-spread} subsequently changes with the particle
configuration. Its initial values characterise the imposed change
of geometry. The fractions $\widehat F_{a,I}^{(\gamma)}(T)$
\eqref{eq:cpc-subset-result} estimate $F_{a,I}^{(\gamma)}(T)$,
the probability of reaching $a_I$ before $b_I$ and by time $T$.
The critical values \eqref{eq:subsetcritical} follow from the spread
equation for an isolated group. The term $A_I$
\eqref{eq:cpc-outside-spread} describes the contribution of the
surrounding particles to the evolution of $R_I$. The simulations therefore quantify
how a specified surrounding configuration affects subset contraction.

In the middle and lower rows of Figure~\ref{fig:cpc-subsets}, the
initial and later coordinates of one trajectory in each dimension are shown,
at $\xi=1/2$ and $\gamma=1$. We use trajectory index zero for both
examples. The later configuration is the first saved state satisfying
$R_I(t)\le R_I(0)/2$, before a contraction or expansion event
is recorded for $I$ by \eqref{eq:shift}. Its time,
relative spread $R_I(t)/R_I(0)$ and eigenvalue fractions $q_{I,j}$
from \eqref{eq:shape-fractions} are printed above each view.
Blue points are the designated particles $I=\{1,\ldots,k\}$;
grey points are the other particles. The numbers identify particles
and remain fixed between the two times. Coordinates are measured
relative to the current subset centre:
\begin{equation}\label{eq:cpc-subset-centred}
y_{I,i}=X_i-\bar X_I,\qquad i=1,\ldots,N.
\end{equation}
Each initial/later pair uses the same coordinate limits. The orange
principal-axis markers have half-lengths
$2\sqrt{\lambda_{I,j}}$, where $\lambda_{I,j}$ are the eigenvalues
\eqref{eq:shape-eigenvalues}; the two-dimensional ellipse has these
semiaxes. They indicate the directions and relative extents described
by the tensor $Q_I$ \eqref{eq:shape-tensor}.

In the two-dimensional example, the later eigenvalue fractions
are approximately $(0.989,0.011)$, so the contracted subset is
nearly aligned along one direction. Its largest fraction $q_{I,1}$
increases from $0.928$ to $0.989$. In the three-dimensional example,
the later fractions are approximately $(0.533,0.433,0.034)$:
the subset has a small extent perpendicular to the plane of its
first two principal directions. Its smallest fraction $q_{I,3}$
increases from $0.009$ to $0.034$ while the total spread approximately
halves. These selected trajectories illustrate
how size and shape can be read together from $R_I$ and $Q_I$.

\FloatBarrier

\subsection{Larger particle systems}

The algorithm in Section~\ref{sec:algorithm} is applied to
$N=50,100,300$ particles in
three-dimensional free space, $d=3$. For each $N$, one initial
configuration with spread $R_0=1$ \eqref{eq:Rcom} is used at
normalised attraction $\xi=0,1/2,1$. The parameter $\xi$ 
\eqref{eq:cpc-xi} places $\kappa$ relative to the lower and upper
critical values \eqref{eq:critical}. The values $\xi=0,1/2,1$
correspond to the lower threshold, midpoint and upper threshold.
At fixed $\xi$, the unmodified whole-cloud equation \eqref{eq:BESQ}
has the same Bessel dimension for every $N$:
\begin{equation}\label{eq:cpc-fixed-xi-dimension}
\delta=(N-1)(d-\kappa/2)=2(1-\xi).
\end{equation}
Thus fixing $\xi$ keeps the Bessel dimension $\delta$
\eqref{eq:cpc-fixed-xi-dimension} constant as $N$ varies.
The observation levels $a=0.05,b=4$, observation time $T=2$ and numerical
settings \eqref{eq:cpc-baseline} are fixed. The completed samples
contain $M=256$ trajectories per attraction strength for $N=50,100$.
For $N=300$, the counts are $M=29,30,30$ at $\xi=0,1/2,1$,
respectively.

In Table~\ref{tab:cpc-large}, $M$ is the number of completed
trajectories at each setting, and $m_a$ counts those satisfying
$\tau_a\le T$ and $\tau_a<\tau_b$ \eqref{eq:counted-contraction}.
Their contraction fraction is $\widehat F_a(T)=m_a/M$
\eqref{eq:empirical-incidence}. The final column gives the
two-sided 95\% exact binomial interval calculated from $(m_a,M)$,
with a 2.5\% probability in each tail.
The fractions and intervals describe the completed sample.

\begin{table}[htbp]\centering
\caption{Whole-cloud contraction by $T=2$ among $M$ completed
trajectories: fractions $\widehat F_a(T)$
\eqref{eq:empirical-incidence} and binomial intervals.}
\label{tab:cpc-large}
\small
\setlength{\tabcolsep}{4pt}
\begin{tabular}{rrrrcc}
\toprule
$N$&$\xi$&$M$&$m_a$&
\shortstack{Contraction fraction\\$\widehat F_a(T)$, \eqref{eq:empirical-incidence}}&
\shortstack{95\% binomial\\interval}\\
\midrule
50&0&256&79&0.3086&$[0.2526,0.3691]$\\
50&0.5&256&160&0.6250&$[0.5626,0.6845]$\\
50&1&256&194&0.7578&$[0.7006,0.8090]$\\
100&0&256&82&0.3203&$[0.2636,0.3813]$\\
100&0.5&256&122&0.4766&$[0.4140,0.5397]$\\
100&1&256&195&0.7617&$[0.7047,0.8126]$\\
300&0&29&11&0.3793&$[0.2069,0.5774]$\\
300&0.5&30&18&0.6000&$[0.4060,0.7734]$\\
300&1&30&24&0.8000&$[0.6143,0.9229]$\\
\bottomrule
\end{tabular}
\end{table}

The completed-sample contraction fractions $\widehat F_a(T)$
increase across the three tested values of $\xi$.
The numerical-refinement comparisons in Figure~\ref{fig:cpc-refinement}
concern $N=50,100$. The $N=300$ examples below illustrate the
particle configurations and the evolution of their spread and shape.

\begin{figure}[htbp]\centering
\includegraphics[width=\linewidth]{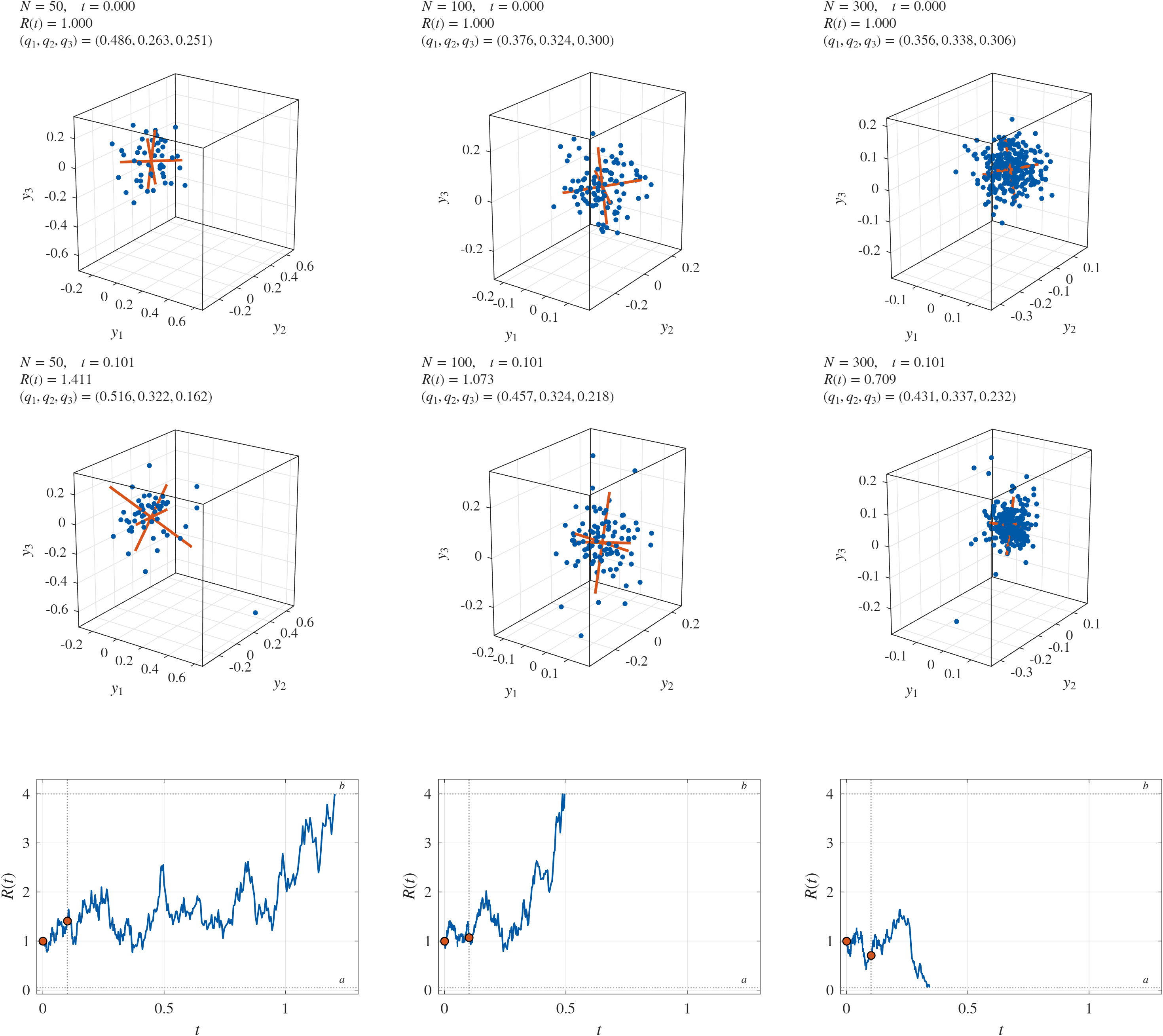}
\caption{Top/middle: initial/later configurations in $d=3$ at $\xi=1/2$,
in coordinates \eqref{eq:cpc-centred-coordinates}.
Orange markers have half-lengths $2\sqrt{\lambda_j(Q)}$.
Bottom: $R(t)$ \eqref{eq:Rcom}; circles identify the configurations
above, and dotted horizontal lines mark $a,b$.
Each initial/later pair uses one spatial scale.}
\label{fig:cpc-large-geometry}
\end{figure}

In the upper two rows of Figure~\ref{fig:cpc-large-geometry}, configurations
at $\xi=1/2$ are shown initially and at the first saved time at or after
$t=0.1$.
Each example uses trajectory index zero;
all three trajectories have completed. The actual times and
whole-cloud spread $R(t)$ \eqref{eq:Rcom} are printed in the panels.
For the whole cloud, the shape tensor and its ordered eigenvalue
fractions are
\begin{equation}\label{eq:cpc-whole-shape}
Q=Q_{\{1,\ldots,N\}},\qquad
q_j=\frac{\lambda_j(Q)}{\operatorname{tr}Q},\qquad
q_1\ge q_2\ge q_3,
\end{equation}
using \eqref{eq:shape-tensor}--\eqref{eq:shape-fractions}.
The orange principal-axis markers have half-lengths
$2\sqrt{\lambda_j(Q)}$ to make their directions more visible.
The fractions $q_j$ quantify anisotropy independently of size.

The fixed initial spread $R_0=1$ implies an initial root-mean-square
distance from the centre of $\sqrt{2/N}$, by \eqref{eq:group-rms}.
It is approximately $0.200$, $0.141$ and $0.0816$ for
$N=50,100,300$. This explains the smaller initial spatial extent
at larger $N$. At the later displayed times, the spreads are
approximately $1.411$, $1.073$ and $0.709$, respectively.
Thus the first two displayed clouds have expanded overall and
the third has contracted. In all three examples, $q_1$ increases
and $q_3$ decreases: their extent becomes less evenly distributed
among the principal directions. These changes in the eigenvalue
fractions $q_j$ \eqref{eq:cpc-whole-shape} describe the three
selected trajectories.

In the bottom row, the spread $R(t)$ \eqref{eq:Rcom} is plotted
along each of these trajectories, using the saved particle coordinates. Straight segments join successive recorded values up to
the numerical whole-cloud exit detected by \eqref{eq:shift}.
Circles mark the times of the two configurations above, and horizontal
dotted lines mark the observation levels $a=0.05$ and $b=4$.
All three histories use the same time and spread scales.
For $N=50,100$, expansion is recorded at approximately
$t=1.204,0.494$, respectively; for $N=300$, contraction is recorded
at approximately $t=0.343$, using the detection rule \eqref{eq:shift}.

The three-dimensional coordinates are displayed relative to the cloud
centre, using
\begin{equation}\label{eq:cpc-centred-coordinates}
y_i=X_i-\bar X,\qquad i=1,\ldots,N.
\end{equation}
The three coordinate axes and perspective view show the spatial
arrangement. Each initial/later pair uses the same coordinate limits,
viewing direction and equal length scale in all three directions.
The limits are chosen separately for each particle number to include
every particle and principal-axis marker.
Saved coordinates allow size, shape and designated-subset geometry
to be examined along the same trajectory.

\FloatBarrier

\clearpage

\section{Portable software and reproducible examples}\label{sec:software}

\subsection{Software and outputs}

The package combines a C particle solver with Python commands for compilation, execution, continuation and analysis. It implements the particle equations
\eqref{eq:particles}, using the default modified drift kernel $K_\varepsilon$
\eqref{eq:kernel} and the numerical procedure in
Section~\ref{sec:algorithm}. Simulation requires Python~3.10 or later and GCC with C99 support. CSV analysis uses only the Python standard library. The tested systems are Windows with GCC~8.3, Ubuntu~24.04 with GCC~13.3, and Fir Linux compute nodes
with GCC~12.3.1. MATLAB is used only to generate figures; the supplied scripts were tested
with R2025b.

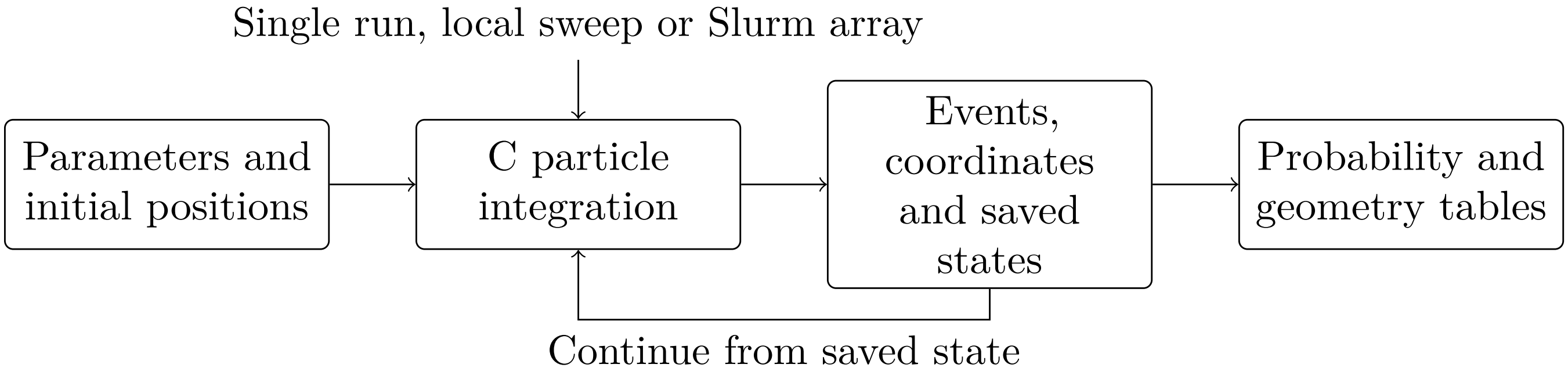
\begin{figure}[htbp]
\centering
\resizebox{\linewidth}{!}{\begin{tikzpicture}[every node/.style={font=\small},
box/.style={draw,rounded corners=2pt,align=center,text width=2.5cm,minimum height=1.1cm}]
\node[box] (input) at (0,0) {Parameters and\\initial positions};
\node[box] (solver) at (3.5,0) {C particle\\integration};
\node[box] (files) at (7,0) {Events, coordinates\\and saved states};
\node[box] (analysis) at (10.5,0) {Probability and\\geometry tables};
\node[align=center] (launch) at (3.5,1.35) {Single run, local sweep or Slurm array};
\draw[->] (input)--(solver);
\draw[->] (solver)--(files);
\draw[->] (files)--(analysis);
\draw[->] (launch)--(solver);
\draw[->] (files.south)--(7,-1.15)--node[below]{Continue from saved state}(3.5,-1.15)--(solver.south);
\end{tikzpicture}}
\caption{Execution and analysis of the portable source package.}
\label{fig:software-flow}
\end{figure}

Figure~\ref{fig:software-flow} shows the execution and analysis workflow. Each JSON input specifies $N$, $d$, $\kappa$, the observation levels $a,b$, the observation time $T$, numerical controls, a random-number seed and the trajectory count $M$. Initial coordinates are read from a text file. Monitored subsets consist of the first $k$ particle labels for each requested size $k$. Reordering the coordinate rows selects a different designated subset.

Each trajectory is stored separately, with its stopping events, particle coordinates, parameters, build records, and checksums. A saved continuation state contains the
particle coordinates, simulation time, random-number generator state
and pending Brownian increments. Repeating an execution command verifies completed output
and continues unfinished paths. Continuation requires the same executable,
parameters and a compatible binary-checkpoint format. The event CSV files
and coordinate files are portable across the tested operating systems.
Each line of \texttt{coordinates.jsonl} contains one JSON object
representing a saved numerical state.

The \texttt{summarize} command reports the terminal contraction fraction $\widehat F_a(T)$ \eqref{eq:empirical-incidence} and a 95\% Wilson interval for completed ensembles. With $m_a$ recorded contractions and $u$ unresolved paths, it reports the bounds \eqref{eq:incomplete-bounds} and an uncertainty envelope extending from the Wilson lower limit for $m_a/M$ to the upper limit for $(m_a+u)/M$. The \texttt{analyze} command reports $\widehat F_a(t)$, $\widehat F_b(t)$ and $\widehat S(t)$ at requested times, with bounds
when outcomes remain unresolved. With \texttt{--geometry}, it also calculates $R_I$, $Q_I$ and $q_{I,j}$ from saved coordinates, as defined in \eqref{eq:group-spread}, \eqref{eq:shape-tensor} and \eqref{eq:shape-fractions}. Geometry records stop at each subset's recorded event time, omit duplicate numerical states, and retain the source filename and line number.

\subsection{Reproducing the examples}\label{sec:software-figures}

Table~\ref{tab:software-commands} lists installation and local execution commands. Run these commands from the repository root. On Linux, use \texttt{python3} in place of \texttt{python}. The installation checks include a short six-particle example with

\begin{equation}\label{eq:software-example}
N=6,\qquad d=3,\qquad \kappa=5.6,\qquad
T=0.02,\qquad M=8.
\end{equation}

A second short example, \texttt{cloud50.json}, uses $N=50$, $d=3$, $T=0.02$ and one trajectory. These check installation, output generation and analysis.

\begin{table}[htbp]
\centering\small
\begin{tabular}{@{}>{\raggedright\arraybackslash}p{0.27\linewidth}p{0.69\linewidth}@{}}
\toprule
Operation & Command\\
\midrule
Check prerequisites & \texttt{python code/cpc.py doctor}\\[3pt]
Compile & \texttt{python code/cpc.py build}\\[3pt]
Run eight trajectories & \texttt{python code/cpc.py run}\newline
\texttt{code/examples/cloud6.json results/cloud6}\\[3pt]
Final statistics & \texttt{python code/cpc.py summarize results/cloud6}\\[3pt]
Time and geometry & \texttt{python code/cpc.py analyze results/cloud6}\newline
\texttt{--geometry}\\[3pt]
Installation tests & \texttt{python code/check\_installation.py}\\[3pt]
Brownian reference check & \texttt{python code/verify\_reference.py}\\
\bottomrule
\end{tabular}
\caption{Local execution and analysis from the repository root. Wrapped commands are entered on one line.}
\label{tab:software-commands}
\end{table}

Appending \texttt{--index 0} to the run command selects the first
trajectory. The \texttt{sweep} command executes a list of
parameter files sequentially. Each configuration has its own output directory.
Different seeds specify
independent ensembles; matching the seed and trajectory index permits the
numerical comparisons described in Section~\ref{sec:refinement}.

To verify the supplied observations and prepare their figure scripts, run from the repository root:
\begin{verbatim}
python code/prepare_sample.py --verify-only
python code/make_figures.py data/examples --output results/figures
\end{verbatim} 

These commands do not require a new simulation. The supplied observations comprise three two-particle ensembles and one six-particle trajectory. The verification command checks the sample files in place. To copy the verified sample to a chosen directory, use, for example,

\begin{verbatim}
python code/prepare_sample.py --output results/sample
\end{verbatim}

Figure preparation verifies the completed outputs and writes two standalone MATLAB scripts to \texttt{results/figures/}, relative to the repository root. In MATLAB, change to that directory and run \texttt{make\_first\_passage} and \texttt{make\_geometry}. Each script embeds its observations and calculations and produces PDF and PNG figures. The scripts also save the PDE predictions and grid-refinement comparison in JSON files and the geometry values in CSV format. Checksums of the source event and coordinate files are retained in \texttt{FIGURE\_INPUTS.json}.

To recompute the four examples, build the solver and run \texttt{python code/run\_paper\_examples.py} from the repository root. This executes 769 trajectories, stores outputs in \texttt{results/paper/}, and generates the MATLAB scripts in \texttt{results/paper\_figures/}, all relative to the repository root. Run the same two MATLAB commands from that directory. The scripts in \texttt{code/matlab/} retain the supplied observations, whereas generated scripts contain observations from the selected results directory.

The three pair examples use the particle number, spatial dimension,
initial spread and observation parameters 
\eqref{eq:cpc-passage-settings}. Their settings are
\begin{equation}\label{eq:software-passage-controls}
M=256,\qquad \ell=3,\qquad \varepsilon=0.01,\qquad
\eta=0.25,\qquad \beta=0.4.
\end{equation}

Here $\ell$ is the refinement level \eqref{eq:refinement-level},
$\varepsilon$ is the modification radius of $K_\varepsilon$
\eqref{eq:kernel}, $\eta$ controls the step bound
\eqref{eq:boundary-bound} near the observation levels, and $\beta$
is the coefficient in the first-arrival detection conditions
\eqref{eq:shift}.

The examples use $h_{\max}=0.02$ and $c_B=c_F=c_L=0.8$ \eqref{eq:step-bounds}. In the input files, \texttt{c\_drift} and \texttt{c\_stiff} are both 0.2 and \texttt{drift\_multiplier} is 4; the latter multiplies those two step-control coefficients, giving $c_F=c_L=0.8$, without changing the attraction strength $\kappa$.

\begin{figure}[htbp]\centering
\includegraphics[width=\linewidth]{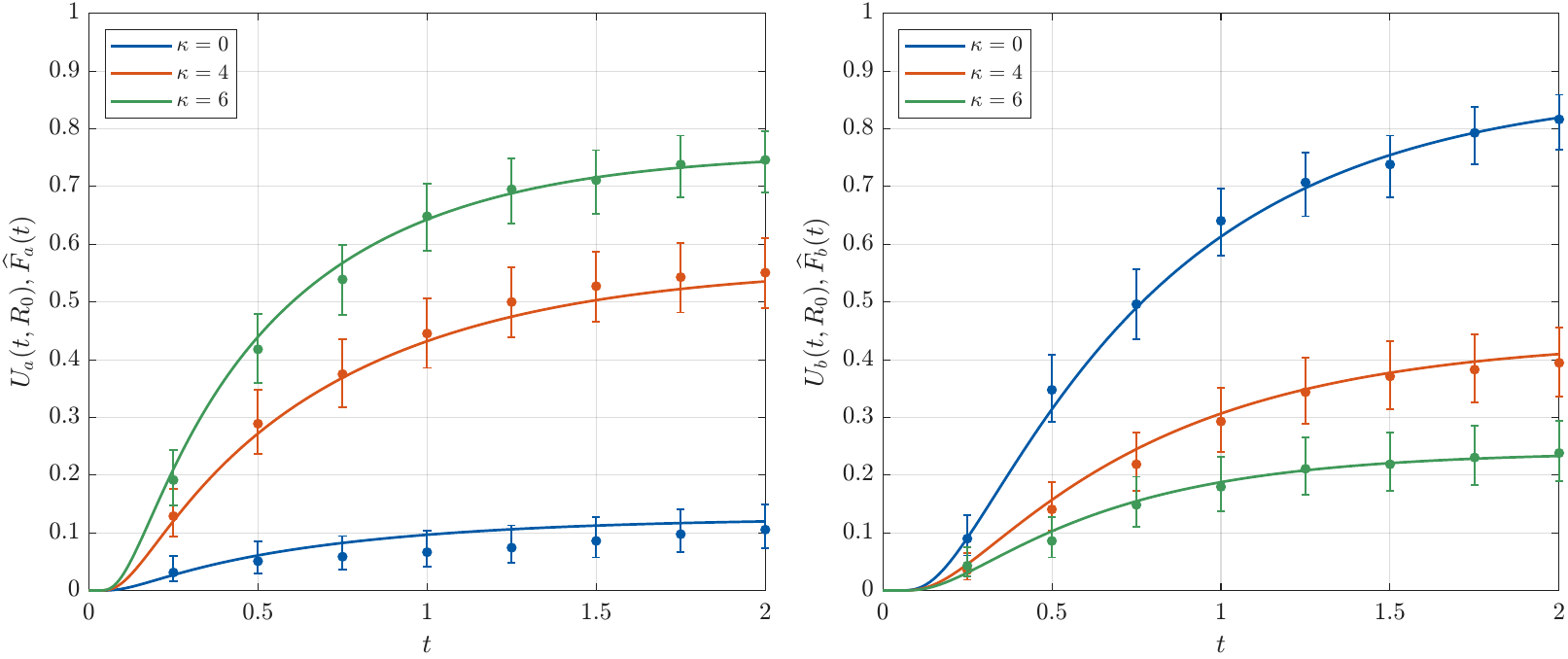}
\medskip
\includegraphics[width=\linewidth]{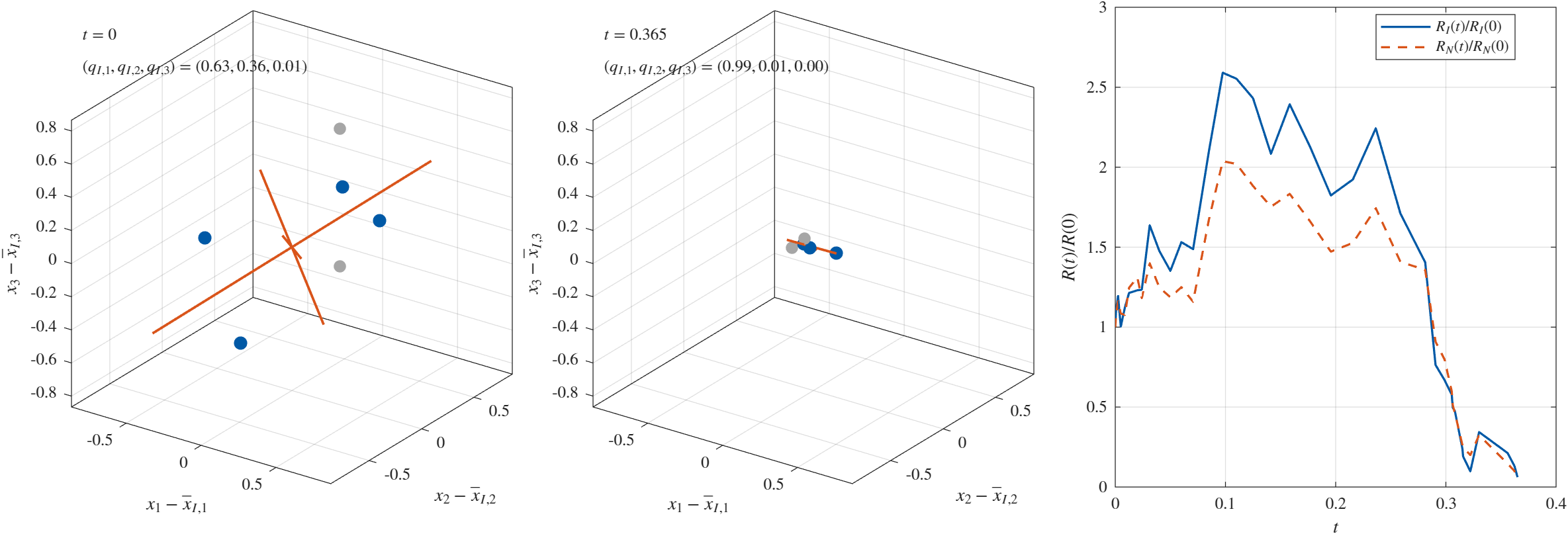}
\caption{Reproducible examples. Top: $\widehat F_a,\widehat F_b$
\eqref{eq:empirical-incidence} and $U_a,U_b$ \eqref{eq:pair-U} from
\eqref{eq:modified-pair-pde}--\eqref{eq:modified-pair-data}.
Bottom: configurations of $I=\{1,2,3,4\}$, principal axes of $Q_I$
\eqref{eq:shape-tensor}, and relative spreads $R_I(t)/R_I(0)$,
$R_N(t)/R_N(0)$ from \eqref{eq:group-spread}.}
\label{fig:software-examples}
\end{figure}

In the upper panels of Figure~\ref{fig:software-examples}, the fractions
$\widehat F_a(t),\widehat F_b(t)$ \eqref{eq:empirical-incidence}
are compared with $U_a(t,R_0),U_b(t,R_0)$ \eqref{eq:pair-U}, obtained
from \eqref{eq:modified-pair-pde}--\eqref{eq:modified-pair-data}.
The modification radius $\varepsilon=0.01$
\eqref{eq:software-passage-controls} satisfies
\eqref{eq:pair-cutoff-condition}. The drift coefficient in
Problem~\eqref{eq:modified-pair-pde}--\eqref{eq:modified-pair-data}
is therefore $\delta=d-\kappa/2$.
Under the spatial and temporal grid refinement
\eqref{eq:cpc-pde-refinement}, the maximum change in
$U_a(t_j,R_0),U_b(t_j,R_0)$ is approximately
$6.7504\times10^{-5}$ \eqref{eq:cpc-pde-difference}, evaluated
at the output times $t_j$ \eqref{eq:cpc-output-times}. The symbols are shown at
$t=0.25,0.50,\ldots,2$, with pointwise 95\% Wilson intervals.
For example, at $\kappa=4$ the saved sample gives
\begin{equation}\label{eq:software-passage-results}
\widehat F_a(2)=\frac{141}{256}=0.55078125,\qquad
U_a(2,1)\approx0.53556.
\end{equation}

The PDE predicted probability $U_a(2,1)$ \eqref{eq:software-passage-results}
lies within the 95\% Wilson interval for $F_a(2)$ estimated from
these $M=256$ trajectories. The larger validation ensembles are
described in Section~\ref{sec:cpc-validation}. The fourth example uses one six-particle trajectory with
\begin{equation}\label{eq:software-geometry-settings}
N=6,\qquad d=3,\qquad \kappa=5.6,\qquad T=2,\qquad
I=\{1,2,3,4\}.
\end{equation}
The configuration is supplied in \texttt{code/examples/geometry.json}. It uses refinement level $\ell=2$, modification radius $\varepsilon=0.01$, $h_{\max}=0.02$, $c_B=c_F=c_L=0.8$, $\eta=0.25$ and $\beta=0.4$. The whole-cloud observation levels are $a=0.05$ and $b=4$. For the designated subset $I$, the scaled levels \eqref{eq:group-levels} are $a_I=0.03$ and $b_I=2.4$.

Here $R_N=R$ denotes the whole-cloud spread \eqref{eq:Rcom}.
The initial coordinates are supplied in \texttt{code/examples/cloud6.txt}, with
$R_N(0)=1$ and $R_I(0)\approx0.649991$ for the spread
\eqref{eq:group-spread}. The displayed path has index zero and seed
\texttt{20261020001}. In the lower panels of
Figure~\ref{fig:software-examples}, blue points identify $I$ and grey
points the other two particles. Both configurations are centred at
$\bar X_I$ and use the same spatial scale. Principal-axis half-lengths
are $2\sqrt{\lambda_{I,j}}$, where $\lambda_{I,j}$ are the
eigenvalues of $Q_I$ \eqref{eq:shape-eigenvalues}; the displayed
fractions are $q_{I,j}$ \eqref{eq:shape-fractions}. The second configuration, at $t\approx0.365$, is the last saved state before the first contraction or expansion event recorded for
either the subset or the whole cloud by \eqref{eq:shift}. The
accompanying normalised spreads $R_I(t)/R_I(0)$ and $R_N(t)/R_N(0)$ show the change in size alongside the change in shape. The saved coordinate history allows these geometry calculations to be reproduced directly.

\subsection{Verification and execution on the cluster}\label{sec:software-telemetry}

The local tests check exact continuation within one build, reuse of completed
results, detection of changed parameters and corrupted output, exclusion of
simultaneous execution of the same trajectory, and the probability and geometry calculations. The same test commands and short examples have been executed on Windows and Ubuntu.

A separate installation check uses $M=512$ independent two-particle paths
with $d=3$, $\kappa=0$, $R_0=1$ and $T=0.05$. For the corresponding unrestricted Brownian motion, the spread $R(T)$ \eqref{eq:Rcom} has mean and variance
\begin{equation}\label{eq:software-brownian-moments}
\mathbb E[R(T)]=R_0+dT,\qquad
\operatorname{Var}[R(T)]=4R_0T+2dT^2.
\end{equation}
The check uses observation levels $a=10^{-8}$ and $b=100$, and
requires every path to reach $T$ without a recorded boundary event.
Writing $\overline R$ for the sample mean and $s_R^2$ for the unbiased sample
variance, the measurements on both tested systems gave
\begin{equation}\label{eq:software-brownian-results}
\begin{gathered}
\overline R=1.13476122,\qquad s_R^2=0.20468951,\\
\mathbb E[R(T)]=1.15,\qquad \operatorname{Var}[R(T)]=0.215.
\end{gathered}
\end{equation}
The report produced by \texttt{verify\_reference.py} gives the
sampling-error calculation and acceptance criterion for the moments
\eqref{eq:software-brownian-moments}, together with the parameters,
compiler and source checksums.
The first-passage and interacting-particle accuracy studies are given in
Sections~\ref{sec:first-passage} and~\ref{sec:cpc-validation}.

For cluster execution, \texttt{cpc.py slurm} submits independent trajectories as a Slurm array, with one CPU core per task and a configurable concurrency limit. An unfinished task saves its state before the allocation ends and requests requeue of the same array index. Automatic continuation depends on the site's requeue policy; the saved state is retained if the request fails. Submission and continuation decisions are tested with a simulated scheduler. The supplement documents resource settings and manual recovery procedures.

A live Fir test completed the four examples in Section~\ref{sec:software-figures} and verified continuation after a deliberate requeue. It used an explicit \texttt{sbatch} wrapper invoking \texttt{cluster.worker} in a single-index array. Thus the live test establishes this execution route; the public submission command and concurrent-array settings have the separate automated tests described above. The test used one allocated CPU, 1\,GiB of requested memory and a ten-minute limit per allocation. The source was compiled with GCC~12.3.1 using \texttt{-O3 -std=c99 -Wall -Wextra} and linked with \texttt{-lm}. The supplement retains the wrapper, inputs, source hashes, hardware details, allocation records and scheduler accounting.

Table~\ref{tab:software-telemetry} reports execution times for the 256 pair trajectories at each attraction strength. The elapsed trajectory time $t_{\rm comp}$ \eqref{eq:cpc-computing-time} includes integration, coordinate output and filesystem synchronization. Processor time measures user and system CPU time during the C simulation call:
\begin{equation}\label{eq:software-cpu-time}
t_{\rm CPU}=t_{\rm user}+t_{\rm system}.
\end{equation}

Compilation, Python process launch, queuing, archive creation, transfer and local plotting are outside these measurements. For resumed trajectories, elapsed trajectory time is cumulative, while the final CPU metadata covers the final invocation; individual attempt records retain the other process times. Each physical trajectory contributes its cost once, even when it provides several subset outcomes. The 90th percentile uses the ordered observation with index $\lceil0.9M\rceil$. The gap between elapsed and CPU time includes waiting for output and synchronization on the shared filesystem; these measurements are specific to the recorded environment.

\begin{table}[htbp]\centering\small
\caption{Computing times for the pair examples
\eqref{eq:cpc-passage-settings}, \eqref{eq:software-passage-controls}.
The times $t_{\rm comp}$ \eqref{eq:cpc-computing-time} and
$t_{\rm CPU}$ \eqref{eq:software-cpu-time} are in seconds.}
\label{tab:software-telemetry}
\begin{tabular}{@{}rrrrr@{}}
\toprule
$\kappa$ & Mean $t_{\rm comp}$ & \shortstack{Median\\$t_{\rm comp}$} &
\shortstack{90th percentile\\$t_{\rm comp}$} & Mean $t_{\rm CPU}$\\
\midrule
0&0.180594&0.176848&0.243869&0.002624\\
4&0.190857&0.185333&0.256198&0.002836\\
6&0.178126&0.176601&0.235852&0.002809\\
\bottomrule
\end{tabular}
\end{table}

\section*{Code and data availability}
The accompanying reproducibility supplement contains the C source, Python commands, input files, verified outputs of the cluster acceptance test, and standalone MATLAB scripts for the reproducible examples in Section~\ref{sec:software}. The code repository is hosted at \url{https://github.com/Hakeem-Hannoon/ParticleCraft} and is licensed under the MIT license.

\section*{CRediT authorship contribution statement}

Hakeem Hannoon: Data curation, Investigation, Methodology, Software, Validation, Visualization, Writing – review \& editing. 
Damir Kinzebulatov: Conceptualization, Formal analysis, Methodology, Supervision, Validation, Writing – original draft, Writing – review \& editing.
Alexey Shevyakov: Conceptualization, Data curation, Formal analysis, Methodology, Software, Supervision, Validation, Visualization, Writing – original draft, Writing – review \& editing.

\section*{Declaration of competing interest}

Authors declare no competing interests.

\section*{Funding and acknowledgements}

Computations used the clusters of the Digital Research Alliance of Canada. 
A.S. acknowledges support from the Natural Sciences and Engineering Research Council of Canada through Discovery Grant RGPIN-2024-04308.

\section*{Declaration of generative AI and AI-assisted technologies}
OpenAI Codex and Anthropic Claude Code were used to assist with manuscript editing, software preparation and testing, and reproducible figure scripts.

\nocite{ZF,Kumar}
\bibliographystyle{unsrtnat}
\bibliography{references}
\end{document}